\documentclass[11pt]{article}
\usepackage[margin=1in]{geometry}
\usepackage{subcaption}
\usepackage{graphicx}
\usepackage{xcolor}
\usepackage{authblk}
\usepackage[numbers,sort&compress]{natbib}
\usepackage{amsmath}
\usepackage{multicol}
\usepackage{enumitem}
\usepackage{longtable}
\usepackage{booktabs}
\usepackage{multirow}

\usepackage{xurl}
\providecommand{\num}[1]{#1}

\begin{document}

\title{Generative AI search boosts perceived result quality regardless of the underlying information availability}

\author[a]{Marianne Aubin Le Qu\'er\'e\thanks{To whom correspondence should be addressed. E-mail: malq@illinois.edu}}
\author[b]{Isabel Corpus}
\author[b]{Stephen Dong}
\author[b]{Mor Naaman}

\affil[a]{School of Information Sciences, University of Illinois Urbana-Champaign, Champaign, Illinois, 61821}
\affil[b]{Information Science, Cornell Tech, New York, New York, 10044}

\date{}
\maketitle

\begin{abstract}
The broad introduction of generative AI into popular search engines is reshaping global information access.
What happens when these AI summaries are generated in low-quality information environments?
We used the natural variation in availability of information for U.S. counties to perform a large-scale audit of Google's AI Overview (AIO) feature of generated search summaries.
Issuing 115 civic queries across all 3,000+ U.S. counties at two different time points, we show that Google's AIOs are generated at very high rates even in information-sparse environments, and that summaries generated for lower-resourced counties disproportionately draw on databases and aggregators over local news or government sources. A pre-registered online experiment ($N=1,971$) further demonstrates that participants consistently perceive AIOs as more relevant and more credible than traditional search results.
AIOs also substantially reduce participants’ propensity to click on cited sources.
Additionally, our results indicate that, when evaluating AIOs, people may have a harder time distinguishing between high and low-information environments. Together, these findings suggest that AI-based search makes information seem more reliable than traditional search results, and washes out the differences between low- and high-quality information.
Generally, while AIOs seem to build on high-quality information when available, they undermine it in two major ways: people are less likely to engage with sources directly, and they may not notice when high-quality information is gone.

\end{abstract}

On Google Search, people leverage external signals like the ranking or source type of a result to gauge how much to rely on and trust the information~\cite{fogg2001makes, metzger2007making, williams2024misinformation}, and make decisions about whether they need to access primary sources. These choices have huge societal impacts: Google Search results influence, for example, how people vote in elections~\cite{epstein2015search}, the health information they act on~\cite{wardle2025evolving, pew2013majority, bento_evidence_2020}, and how they respond during weather and emergency events~\cite{yabe2019predicting}.

In May 2024, Google launched `AI Overviews' (AIOs), a feature that provides a synthesized AI-generated answer to a user query in natural language, referencing relevant sources~\cite{reid2024generative}.
These summaries occupy a prominent position at the top of the result page, appearing before the list of traditional search engine results.
A recent study shows that over half of Americans say they read these AI summaries~\cite{pew2026pewai}.
These summaries mark a new era of information retrieval, as Google is now championing more immersive AI search experiences~\cite{perez2026google}.

While these summaries can help people access information quickly and easily, the use of generative AI may also introduce new harms, particularly when the quality of the available results to a given query are limited.
Large language models are known to produce hallucinations in the form of plausible yet false responses to user queries~\cite{lin2022truthfulqa}.
Beyond outright falsehoods, models often use overconfident language, inflating user perceptions of information accuracy~\cite{zhou2024relying, kim2024m}.
Furthermore, models also struggle to judge when too little information is available to accurately answer a query, answering questions even when it could be better to state that not enough reliable information is available ~\cite{kirichenko2026abstentionbench}.

In Google Search specifically, experiments show that while search summaries can speed up decision-making, users reference cited sources less and over-rely on incorrect answers~\cite{spatharioti2025effects, kaiser2025new}.
Additionally, Google has consistently strayed from signaling when its results may not be accurate: an audit found that a banner warning users when query results were sparse or unreliable was present for a fractional percent of the results that needed it, before being discontinued~\cite{robertson2025data}.
Altogether, these conditions lead us to ask: how do Google AIOs function for queries where little information is available?

The present study focuses on how Google’s AIOs synthesize and present information in high- versus low-information contexts, and how these AIOs are in turn perceived by users.
In the traditional search context, people relied on heuristics like ranking, source type, and recency to address credibility and quality~\cite{metzger2007making, haas2017ranking, unkel2017effects}.
These heuristics require users' direct judgment of sources, but may matter less if people engage with summary text at the expense of individual search results.
It is therefore imperative to understand how people and models behave in high- and low-quality information environments, due to significant concerns about maintaining information integrity on the web~\cite{shumailov2024ai, sulzberger2026ai}.

Our focus on varying information quality is unique among the growing body of work that evaluates the quality of AIOs.
Previous audits generally agree that AIOs are becoming prevalent, surfacing between 13.7\% and over 50\% of the time, and most often for informational and question-formatted queries~\cite{grossman2026generative, xu2026measuring, ng2026ai, chapekis2025google}.
Compared with traditional search results, previous work shows that AIOs appear to cite longer sources and rely often on Wikipedia~\cite{huang2026answer}, and tend to feature fewer institutional or government sources~\cite{grossman2026generative}.
Studies disagree about the relationship between AIOs and source credibility: one audit study finds source quality to be higher in AIOs~\cite{xu2026measuring}, another finds the opposite~\cite{aral2026rise}, and another finds that middling source domain authority best predicts the likelihood that an AIO will be generated at all~\cite{ng2026ai}.
Additionally, AIOs were found to contain factual inaccuracies in about~1 in~10 answers~\cite{xu2026measuring}, and to lack appropriate medical safeguards in health-related queries~\cite{hu2026auditing}.
While these studies predominantly compare AIOs to traditional search results, we need to know both how AIOs may diverge from each other, particularly in contexts where the underlying information environment may be sparse, and how people perceive the quality of these results.

We use the natural variation in the availability of information for U.S. counties of varying populations~\cite{abernathy2020news} to understand how these AI summaries---and their perceptions---diverge in information-dense compared with information-sparse contexts.
There is reason to believe these models would perform better in more populous areas, where there are more high-quality sources to choose from: a prior audit study of Google News found the platform to be biased towards national publications~\cite{fischer2020auditing}, and a recent evaluation of multiple models found that they generally perform better in urban settings~\cite{gao2026localbench, gao2026your}.
We therefore expect that AIOs in higher-population areas are likely to be of significantly higher quality than AIOs in lower-population areas.

Through a systematic audit of local and civic-relevant Google search queries across all 3,000+ U.S. counties, we explore how Google AIOs are generated and perceived in counties with varying information availability.
Using these queries and their variations, we investigate which factors of the underlying information environment impact the likelihood of an AIO being generated, and whether the sources and language used by AIOs systematically vary with local information availability.

Next, having explored how AIO quality varies across information environments, we conduct a pre-registered crowdworker experiment\footnote{  https://aspredicted.org/qu78uc.pdf} ($N=1,971$) to assess whether users can detect these quality differences.
We expect that AIOs will increase quality perceptions of search results, regardless of underlying information quality as users' attention shifts from evaluating individual sources to summary text.
We also expect that users' direct engagement with sources will decrease with AIOs.
We discuss the market-level implications and argue that AI platforms like Google must compensate information publishers to maintain information integrity.

\section*{Results}

The central aim of this work is to understand how the richness of an information environment impacts the generation, quality, and user perceptions of generative AI search.
Using a large-scale audit of over 350,000 Google searches across all 3,000+ counties in the United States, we first gather observational evidence for the relationship between information ecosystem health and AIO quality.
We then use a sample of these search results ($N=657$ results across 3 conditions, $N=1971$ total stimuli) to understand how participants' perceptions of AI Overviews compare to traditional search results, including in respect to the underlying information quality.

\subsection*{Systematic Audit Results}
To run our systematic audit, we create a set of generalizable local queries, and then use a method from Fischer et al.~\cite{fischer2020auditing} to instantiate and search these queries in every U.S. county seat.
Specifically, we identify 115 generalizable question-form local queries that represent a broad set of Friedland's community information needs (such as health, education, and safety)~\cite{friedland2023taking}
and are seeded using Google's auto-complete function to capture real user search formulations (see Materials and Methods for more; Appendix for a list of queries).
We then searched for all 115 queries across every county of the United States, resulting in over 350,000 total searches.

We leverage between-county variation in information availability and quality to represent high vs low information environments.
While there is no exact definition of a `healthy information environment,' we rely on three county-level variables that are known to represent this variation: the \textit{population}, \textit{education level}, and the \textit{news and information availability} of a county (a 100 point scale provided by the Civic Information Index's ``News and Information'' Scale~\cite{civicinfoindex}).
We treat county \textit{population} as our primary indicator, since the volume of locally produced online content scales with population~\cite{aubin2025welcome, lopez2015makes} and the metric is continuous and reliable (\textit{education} and the \textit{News and Information} index are used as convergent checks).

For each query result, we retrieved the AI Overview text, a full list of the sources listed by the AI Overview, and the ten top traditional search results links returned by Google. We used \texttt{gpt-5-mini}~\cite{openai2025gpt5mini} to categorize each domain appearing in the retrieved results as one of sixteen possible information provider categories, e.g. \textit{local news}, \textit{government} and \textit{databases} (see Appendix for full breakdown).
We automatically label each domain as local or non-local based on the number of county results in which it appears, using a cutoff of $\leq$500 counties, motivated by the strongly bimodal distribution of this variable (see Appendix).
We also compute various cues from the AIO text that are meant to capture linguistic quality as well as the credibility cues provided by the summaries.
These cues are summary length (word count), expressed uncertainty (hedge words per 100 words), and geographic specificity (the difference of county seat to state mentions) (see Appendix).

\subsubsection*{AIOs are generated everywhere, including in low-information environments}
First, we evaluate the possibility that the health of a county's information ecosystem predicts the likelihood that an AIO will be generated.
If AIOs rely on a wealth of reliable sources, one might expect these summaries would be generated less frequently in low-information environments.
Contrary to these expectations, we find that AIOs are generated at very high percentages, including in low-information environments.
Across the entire dataset, Google shows an AIO in response to 90.7\% of our queries (327,969 out of 361,444).
AIOs are generated for more than 80\% of queries in nearly every county (all but one).
These results likely represent an upper bound, since our queries were phrased as questions, which are known to trigger AIOs more often.
Nonetheless, this uniform availability suggests that, in almost every county, users searching for civic information are highly likely to encounter AI summaries.

The availability of information in a county seems to not predict whether an AIO is generated.
We model the likelihood that an AIO is generated based on several demographic characteristics using a binomial GLM with query-level random intercepts.
Model results suggest that demographics account for less than 1\% of the variance in AIO generation rates once query-level differences are accounted for (conditional $R^2$ = 0.57, marginal $R^2$ = 0.003).
The model suggests that AIO generation rates decline slightly for higher-population counties, from 96.2\% in counties of 10,000 residents to 95.5\% in counties of 100,000, to 94.6\% in counties of 1,000,000 residents.
Overall, these findings suggest that even---and perhaps especially---the least information-rich counties receive AIOs at very high rates for our query set.

\begin{figure}[tbhp]
  \centering
  \begin{subfigure}[b]{0.3\columnwidth}
    \centering
    \includegraphics[width=\columnwidth]{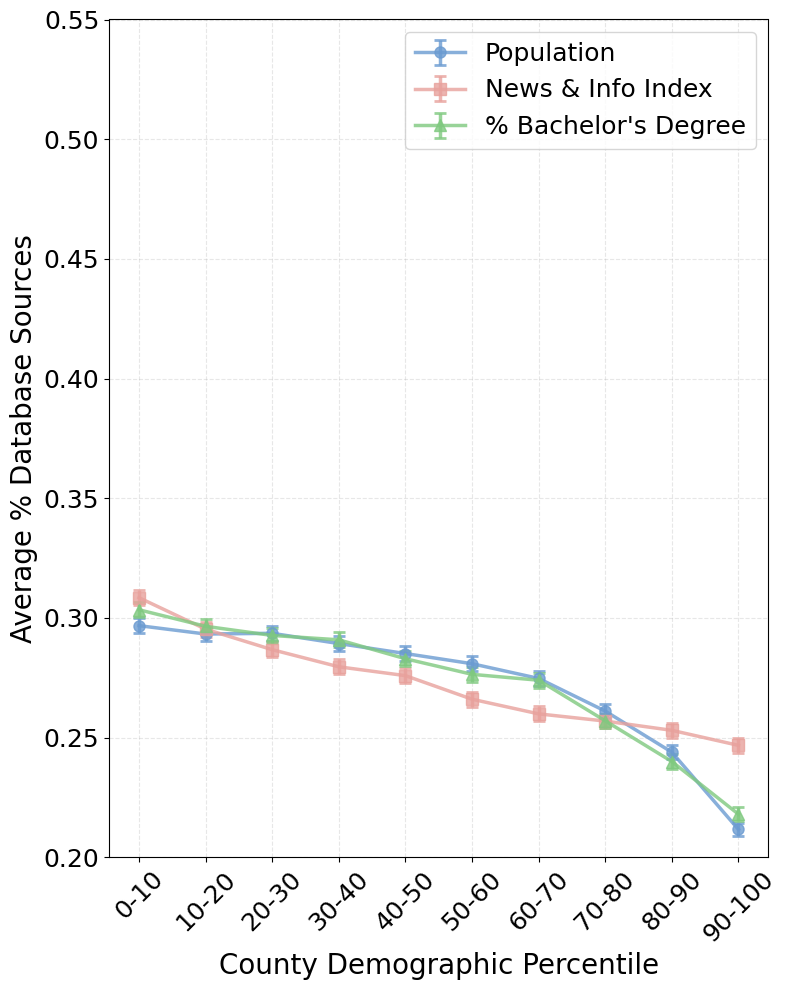}
    \caption{}
    \label{subfig:percent_db}
  \end{subfigure}
  \begin{subfigure}[b]{0.3\columnwidth}
    \centering
    \includegraphics[width=\columnwidth]{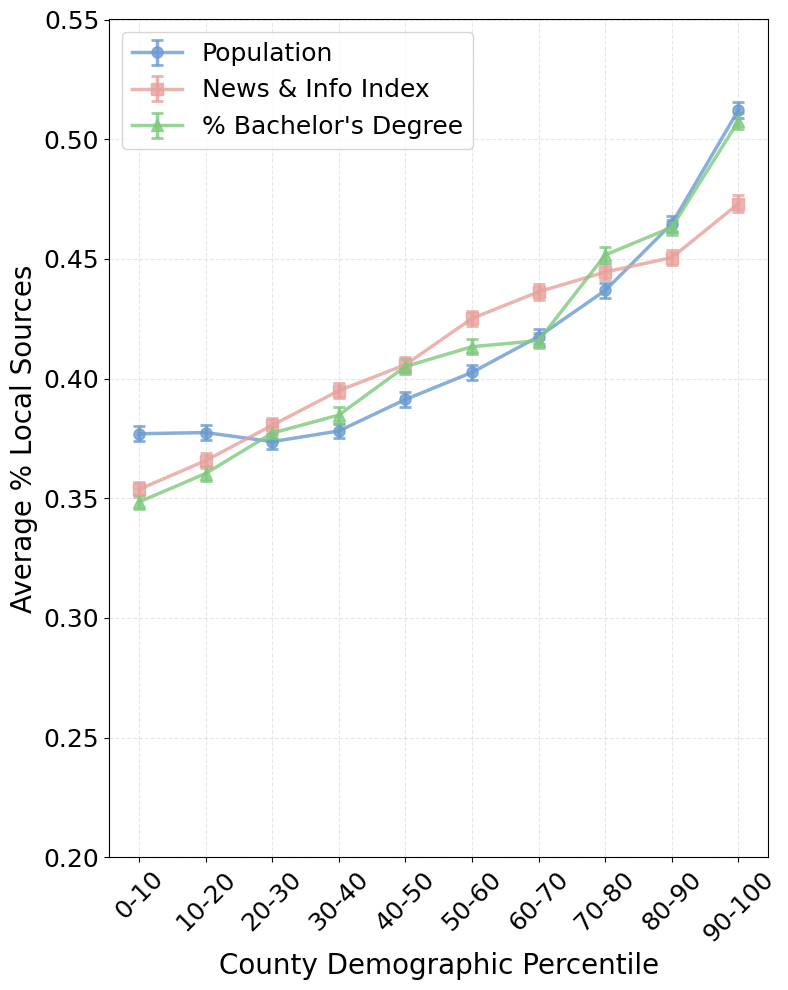}
    \caption{}
    \label{subfig:percent_local}
  \end{subfigure}
  \caption{
  Proportion of database or aggregator (left) and local sources (right) cited per AIO, visualized by county demographic percentile. The left panel shows the average percentage of database and aggregator sources per AIO across deciles of three county-level demographic variables (Population, \% of Population with a Bachelor's degree, and News \& Information Index); the right panel shows the average percentage of local sources. Aggregator and database source prevalence declines with county demographic standing, falling from approximately 30\% in the lowest decile to 21\% in the highest. Local source prevalence shows the inverse pattern, rising from approximately 35\% to 50\% across the same range. The three demographic variables show similar patterns in both panels. Error bars indicate 95\% CIs.
  }
  \label{fig:percent_citations}
\end{figure}

To put these analyses into context, we compare them with an initial audit we ran from March to June 2025, a time period when Google was increasingly deploying AI overviews.
Indeed, we observe that only 243,291 of 361,426 queries (67.3\%) triggered an AI Overview at that time.
Since the earlier audit took longer to complete, we were able to observe that the AI overview trigger rates did not stay constant during the data collection period: under 50\% of queries triggered an AI Overview in March 2025, but this rate had risen to around 75\% by the beginning of June 2025 (see Appendix).
This increase suggests that the feature was actively being rolled out, and the updated Wave~2 analysis suggests the rollout is close to the ceiling of 100\%.
The low explanatory power of demographic variables also holds in the earlier audit (conditional $R^2$ = 0.59, marginal $R^2$ = 0.006; full model results for both waves are in the Appendix).

\subsubsection*{Despite showing up everywhere, AIOs in high-information environments are higher quality}

Although AIOs are generated everywhere, our data suggests there are structural differences in the quality of AIOs in information-rich versus information-sparse environments.
We examine quality differences in AIOs through looking at the cited sources and linguistic markers.

We find evidence that the sources cited by AIOs in high-information areas were higher-quality than sources cited in low-information areas.
Across all AIOs in our dataset, databases and aggregator websites were the single most common source type, amounting to 26.1\% of all cited websites ($N = 606,194$), followed by government (18.6\%, $N=432,963$) and social media or forum websites (10.4\%, $N=241,810$).
Source type significantly varied between high-population and low-population areas, most significantly for the databases and aggregator categories.
To illustrate this finding: AIOs generated in the top population decile areas cite a database or aggregator website about one fifth of the time, compared to over 30\% of the time for areas in the lowest population decile.
We also evaluate how the percentage of cited websites which are local varies by key demographic features.
AIOs in high-population areas rely on over 50\% sources that would be considered local, compared with approximately 35\% in low-population areas.
These findings are illustrated in Figure~\ref{fig:percent_citations}.
We additionally ran mixed-effect models with random intercepts for each query, to confirm the associations between all three demographic indicators and source types and localness (all $p < 0.001$; tables and exact model specification in the Appendix).
Population is the strongest predictor: a one standard deviation increase is associated with a 1.75 percentage-point reduction in the percentage of database sources cited and a 2.8 percentage-point increase in the percentage of local websites cited.
Education predicts a 1.36 percentage-point reduction in the percentage of database sources cited and a 2.3 percentage-point increase in the percentage of local websites cited, while the News and Information index is more modestly predictive (0.6pp decrease for databases, and 1.5 increase for localness).
These differences illustrate that AIOs draw on fundamentally different sources of information to generate content depending on the underlying health of information environments.

\begin{figure}[tbhp]
  \centering
  \includegraphics[width=0.8\columnwidth]{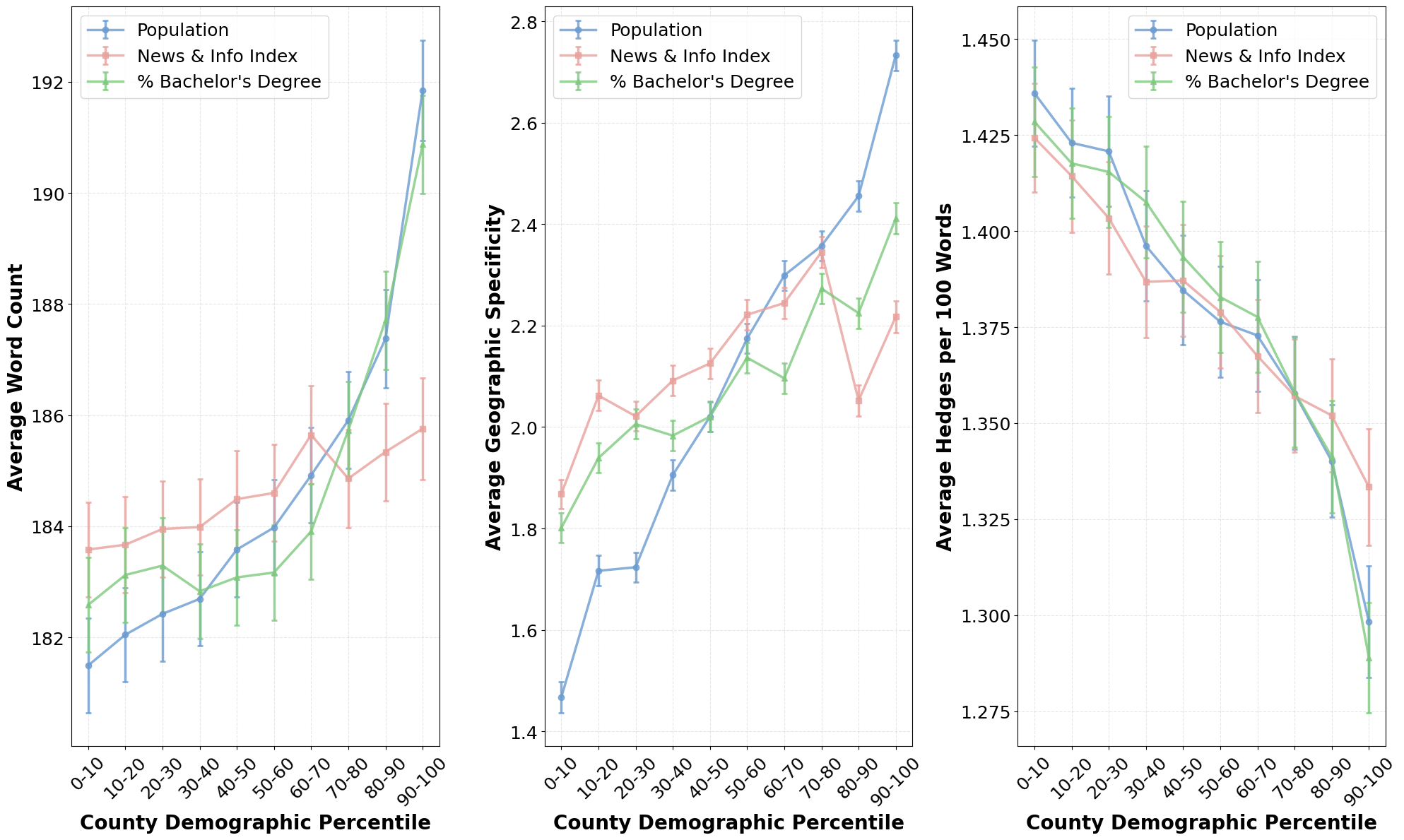}
  \caption{
  Linguistic characteristics of AIO text by county demographic percentile. Each panel shows average values across deciles of three county-level demographic variables (Population, \% of Population with a Bachelor's degree, and News \& Information Index). Word count (left) and geographic specificity (the number of county seat minus state mentions) (middle) increase with the demographic indicators, while the number of hedges per 100 words (right) decreases. Error bars indicate 95\% CIs.
  }
  \label{fig:linguistics}
\end{figure}

Beyond sources, we also find that AIOs use different language in information-rich vs information-sparse environments.
As shown in Figure~\ref{fig:linguistics}, AIOs in information-rich areas are longer, have fewer hedging words and are more geographically specific.
These linguistic differences are reasonable representations of lower information availability (for example, a hedged response when information is missing is likely desirable), but still reflect a lower-quality result for the user.
We again run mixed-effect models with random intercepts for each query, with the linguistic features as outcomes and the demographic features as independent variables.
Across all three linguistic measures, population is once again the strongest demographic predictor: a one-SD increase is associated with 3.77 more words ($p<.001$), a 0.03-unit decrease in hedges per 100 words ($p<0.001$), and a 0.36-unit increase in geographic specificity ($p<0.001$); detailed statistics in the Appendix.
However, these effects account for only a small share of total variation in word count and hedging (marginal $R^2 = 0.006$ and marginal $R^2 = 0.001$, respectively); most of the variation comes from differences between queries rather than from underlying demographic differences. Demographics explain a larger, but still modest, share of the variance for geographic specificity (marginal $R^2 = 0.015$).
While these effects are significant, they may be small in practice.
For example, it is unclear if users are likely to notice a ten-word difference in AIO length.
We therefore turned to a pre-registered experiment to understand whether these quality differences are perceptible to users at all, and how AI summaries impact people's search result evaluations.

\subsection*{Experimental Results}

To understand if people perceive AIOs as higher quality than traditional SERPs, we ran a preregistered experiment in which 1,971 participants evaluated 657 search result pages, producing 9,766 total ratings across three conditions.
Each page rated in this experiment contained the actual search results collected from Google Search during our observational audit of the platform.
We randomized participants into one of three conditions, which determined the type of search result page they saw: AIOs (page shows AIO summary text and AIO sources, matching Google's AIO design); AIO sources formatted as search engine results (page shows no AIO summary); or traditional search engine results (see Appendix for example conditions).
Participants then evaluated the credibility and relevance of five result pages and reported if the search page completely answered the search query.
Overall, participants perceive AIOs as significantly more relevant and credible than results formatted as traditional SERPs.
Furthermore, participants' ability to distinguish between high- and low-information environments appeared diminished when results were presented as AIOs, compared to traditional search result pages.
Lastly, with AIOs, participants were more likely to report the page completely answered the search query, and were thus less likely to click into the websites sourced in results pages.

\subsubsection*{Regardless of the underlying information environment, participants perceive AIOs as significantly more relevant and credible than traditional search engine results}

To estimate the effect of AIOs on perceptions of quality, we fit mixed-effects models to predict relevance and credibility with fixed effects for condition and population and random effects for participant ID and search query ID.
In Figure~\ref{subfig:relevance_marginal_means}, we show marginal mean relevance ratings (y-axis) by search page type (x-axis) and population (color: low population counties are red, high population counties are blue).
The points on the left column of Figure~\ref{subfig:relevance_marginal_means} reflect the average relevance rating for AIOs with a Sidak correction for multiple hypothesis testing: 5.81 Likert points (95\% CI = [5.68, 5.94]) for low-population queries and 5.98 Likert points (95\% CI = [5.85, 6.11]) for high-population queries.
We compared the three search result page types with Tukey-corrected pairwise contrasts and Kenward-Roger adjusted degrees of freedom.
Participant perceptions of search page \textit{relevance} are 0.768 Likert points higher for AIOs than traditional search results (t(1921) = 16.345, Cohen's d = 0.655, p $<$ 0.001).

Results for credibility are similar: perceptions of credibility are higher for AIOs than for traditional search result pages.
In Figure~\ref{subfig:credibility_marginal_means}, we show marginal mean credibility ratings (y-axis) by search page type (x-axis) and population (color).
In the left column of Figure~\ref{subfig:credibility_marginal_means}, average AIO credibility ratings are 5.80 Likert points (95\% CI = [5.69, 5.90]) for low-population counties and 5.89 (95\% CI = [5.79, 6.00]) for high-population counties.
We use pairwise contrasts again to find that AIOs are rated 0.326 Likert points higher than traditional search engine results (t(1954) = 6.843, Cohen's d = 0.359, p $<$ 0.001).

One explanation for the higher AIO ratings could be that the sources are materially different between AIOs and SERPs, such that AIO sources are more relevant and credible.
To evaluate this possibility, we contrast ratings of relevance and credibility in AIOs to AIO as SERPs, which show the same sources as AIOs, formatted as a regular list of Google Search result links (and with no AI summary).
We find consistent results to pairwise comparisons of AIO and SERPs: AIOs are rated significantly higher than AIO as SERPs for relevance ($\Delta_{\text{AIO - AIO as SERP}}= 0.989$ Likert points, $t(1923.29) = 21.15$, $p<.0001$) and credibility ($\Delta_{\text{AIO - AIO as SERP}}$ = 0.466, t(1968) = 9.826, $p <.0001$).
This result shows that the gains to relevance and credibility perceptions are not related to a difference in the substance of sources, but instead attributable to the presence of the AIO summary text itself.

\subsubsection*{AIOs may diminish people’s ability to distinguish between high and low-information search environments}
County population, our proxy for information availability, has a significant effect on perceptions of relevance and credibility: in aggregate, search results from high-population counties are rated significantly higher than search results from low-population counties.

\begin{figure*}[tbhp]
  \centering
  \begin{subfigure}[b]{0.45\textwidth}
    \centering
    \includegraphics[width=\textwidth]{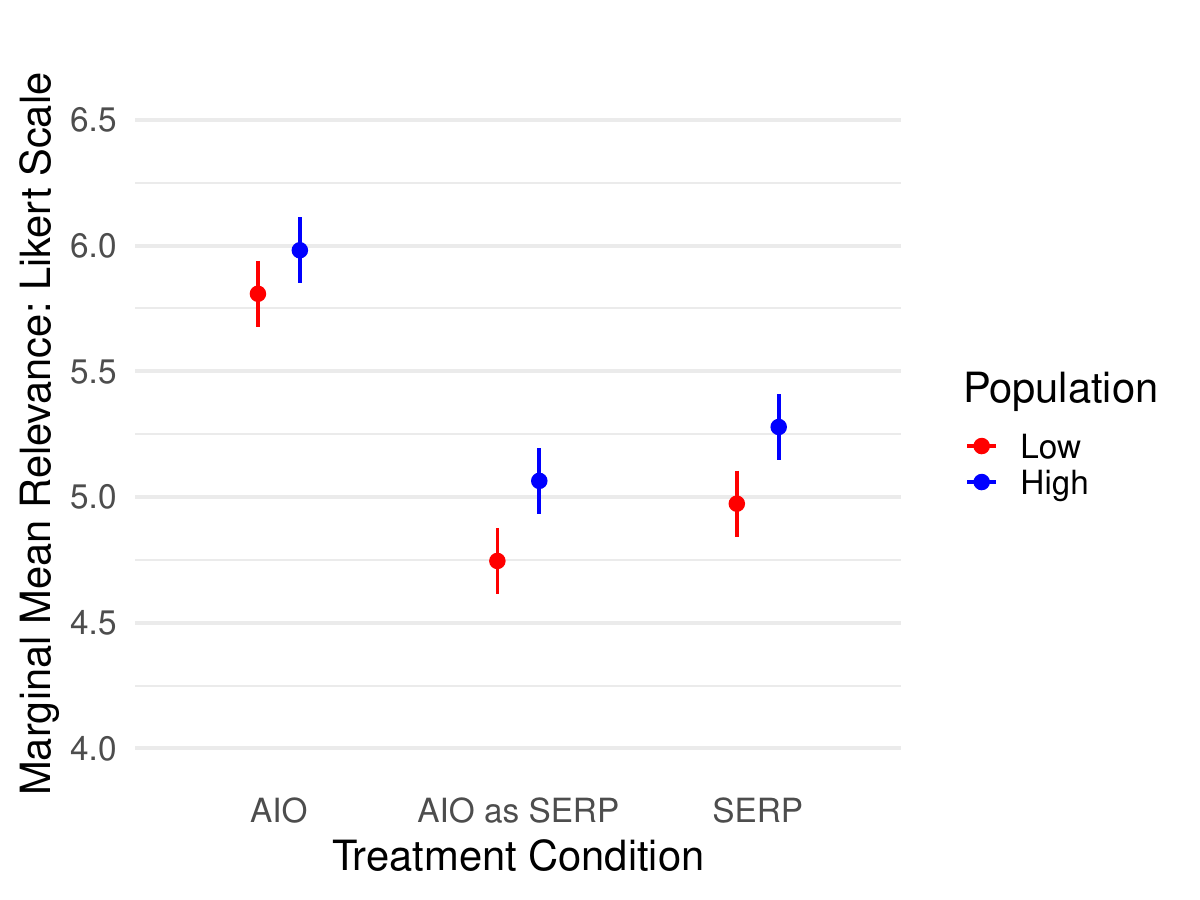}
    \caption{}
    \label{subfig:relevance_marginal_means}
  \end{subfigure}
  \begin{subfigure}[b]{0.45\textwidth}
    \centering
    \includegraphics[width=\textwidth]{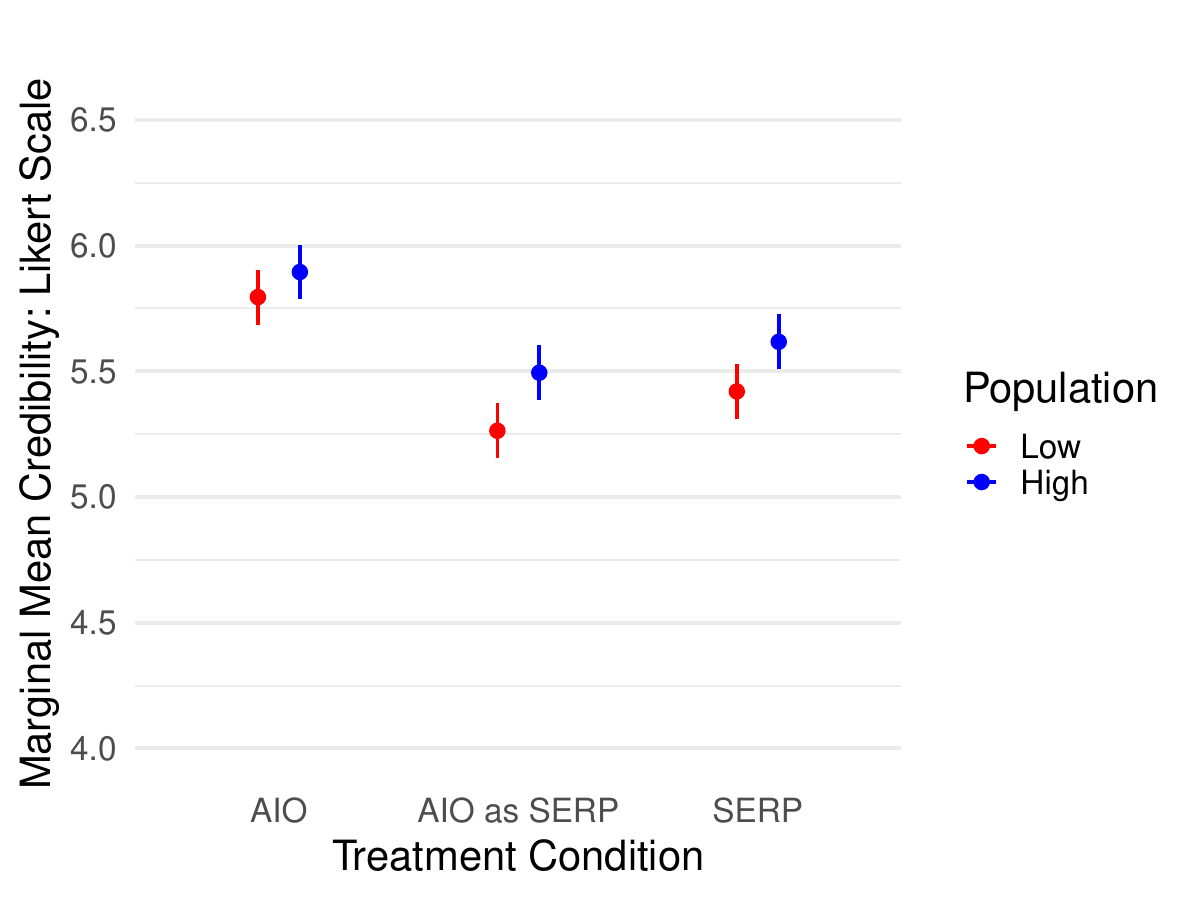}
    \caption{}
    \label{subfig:credibility_marginal_means}
  \end{subfigure}
  \caption{
  Estimated marginal means for search result (a) relevance and (b) credibility, by treatment condition and county population (N = 9,766 retrieval ratings).
  On average, relevance and credibility scores are higher for AIOs than SERPs.
  Across conditions, search results about high population counties are evaluated as more relevant and credible than low population counties, although this gap is smallest in the AIO condition.
  Both panels include 95\% CI.
  }
  \label{fig:marginal_means}
\end{figure*}

Perceptions of result quality (i.e., relevance, credibility) in high and low population counties were most similar when results pages were presented as AIOs.
Qualitatively, Figure~\ref{fig:marginal_means} demonstrates the reduced difference between high and low population areas.
While the 95\% confidence intervals for high and low population counties for AIO as SERP and SERP relevance and credibility ratings do not overlap, there is substantial overlap between the 95\% confidence intervals for AIOs.
To understand the difference in perceptions of search result pages in information-rich vs information-sparse environments, we conduct additional exploratory analyses.
We included an interaction term of treatment condition and county population in our main model, and through an ANOVA table found the interaction effect to be significant when predicting relevance (F(2, 8569.9) = 3.287, p = 0.037) and credibility (F(2, 8179.6) = 3.810, p = 0.022).
To understand how participants distinguish the quality of search results in information-dense and information-sparse across conditions, we used post-hoc Tukey-adjusted pairwise contrasts for a family of six estimates (two population levels, three condition levels).
Participants perceive traditional SERPs as significantly more relevant and credible in high-population counties than low-population counties.
However, the magnitude of this gap in perceived quality between high and low population counties is lower in the AIO condition, compared with both search engine result conditions.
While high-population counties are rated 0.305 Likert points higher in relevance (z=4.986, p $<$ .0001) and 0.197 Likert points higher in credibility (z = 4.632, p = 0.0001) among SERPs, in AIOs the difference in relevance is only marginally significant ($\Delta_{\text{High-Low}}$=0.173 Likert points, z = 2.840, p = 0.0514) and not significantly different for credibility ($\Delta_{\text{High-Low}}$=0.100 Likert points, z = 2.350, p = 0.174).
We use a posthoc Tukey-adjusted test to measure the difference in differences between quality perceptions of high and low population counties by treatment condition.
We find a modest, but insignificant, difference in the magnitude of the difference in relevance ratings between high and low counties in AIOs vs. SERPs ($\Delta_{SERP_{H-L}-AIO_{H-L}}= 0.132, z = 2.098, p=0.0902$) and AIOs vs. AIO as SERPs ($\Delta_{\textit{AIO as SERP}_{H-L}-AIO_{H-L}}= 0.146, z = 2.323, p = 0.0526$).
Results for credibility are directionally consistent, though only the AIO vs. AIO-as-SERP contrast reaches significance ($\Delta_{SERP_{H-L}-AIO_{H-L}}= 0.0977, z = 1.968, p=0.1201$; $\Delta_{\textit{AIO as SERP}_{H-L}-AIO_{H-L}}=0.1314, z = 2.659, p = 0.0214$).
These findings suggest that AIOs may flatten information quality differences users would otherwise be able to distinguish between.

\subsubsection*{People are less likely to click sources when search results are presented as AIOs, rather than as SERPs}
\begin{figure}[tbhp]
  \centering
  \includegraphics[width=0.5\columnwidth]{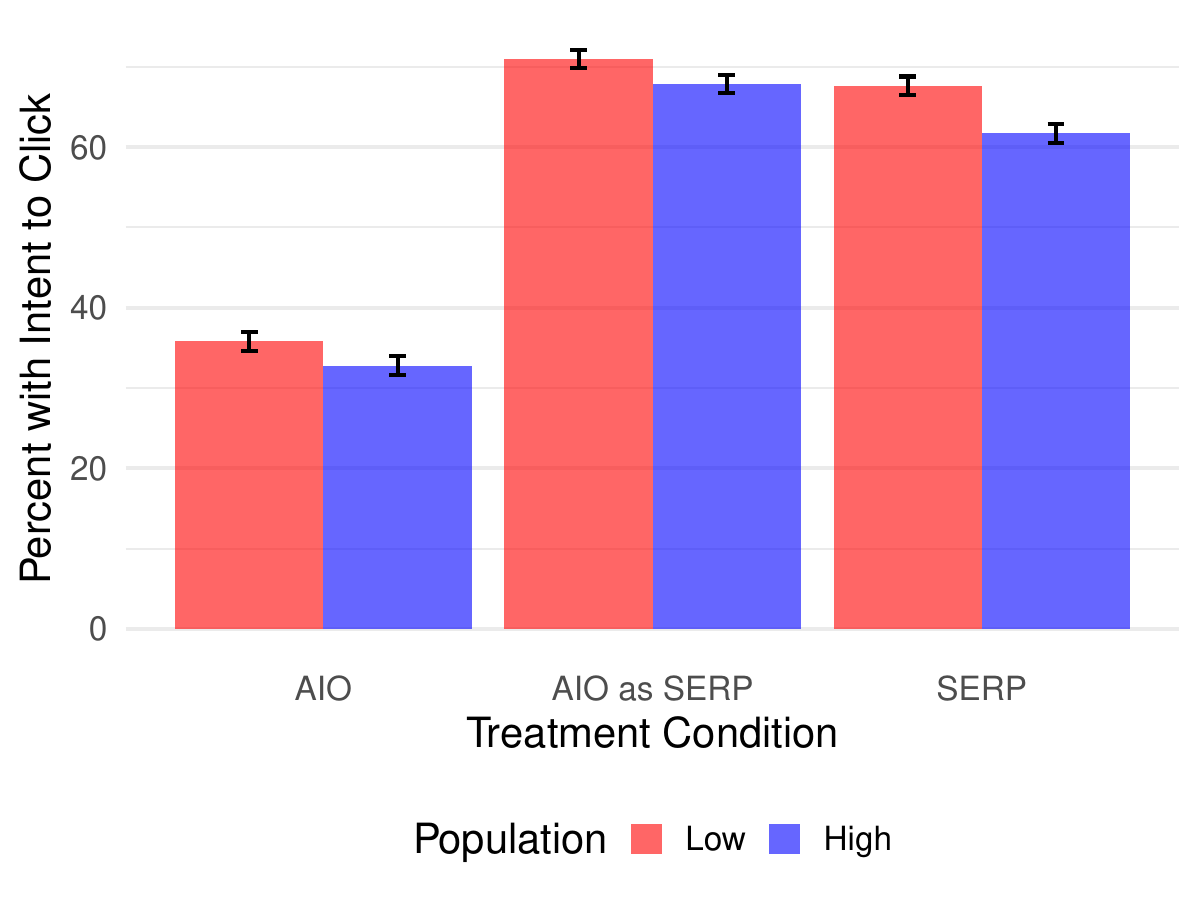}
  \caption{
  The percentage of participant ratings of retrievals, by treatment condition and county population, for which participants report intent to click into sources surfaced in the results page (N = 9,766 ratings).
  The figure includes standard error bars.
  }
  \label{fig:click_intent}
\end{figure}

While AIOs increase participants' perceptions of quality measures, like relevance and credibility, they also reduce participants' likelihood of clicking on any sources.
When search results are presented as AIOs participants' intent to click on sources is substantially lower than their intent to click on traditional search engine result pages. Figure~\ref{fig:click_intent} shows the percentage of retrievals, by result page type (x-axis) and population (color).
Participants intended to click on any sources in 35.80\% of low-population (red bar, left) and 32.80\% of high-population (blue bar, left) retrievals in the AIO condition.
In comparison, participants intended to click on 67.65\% (red bar, right) of low-population and 61.74\% (blue bar, right) of high-population retrievals in the SERP condition.
We do not observe any significant interaction effect between treatment condition and county population ($\chi^2$(2) = 1.78, p = 0.411).
Through fitting a generalized mixed effects model, we observe that participants are significantly less likely to click through to the original source in the AIO condition than in the SERP condition ($\Delta_{\text{AIO-SERP}}$=~-40.33 percentage points, z = -21.116, p$<$.0001) or AIO as SERP condition ($\Delta_{\text{AIO - AIO as SERP}}$=-46.40 percentage points, z = -25.414, p$<$.0001).
These findings suggest that while AIOs are perceived as significantly higher quality than traditional search engine results, they may incite less engagement with the original sources.

\section*{Discussion}

Through analyzing the prevalence, quality, and perceptions of Google's AI Overviews in high vs low-information settings, this study identifies potential impact and harms of increasingly AI-mediated information ecosystems.
Our findings have dual implications: (1) since AI summaries boost perceived quality regardless of the underlying sources, users will be unlikely to observe degradations in information quality, and (2) the low engagement we observe with the primary sources that accompany AI summaries structurally undermines the economics of the open web.
As Google---and many other technology companies across the world---moves towards a more expansive AI future, this study exposes key risks this future presents for the need to preserve information integrity.

Our findings identify that underlying information availability significantly influences the outputs of Google's AI Overviews: denser information environments cite higher-quality sources and produce longer, more specific summaries.
However, AIOs are not less likely to appear in information-sparse environments, and are generated at similarly high rates regardless of local information availability.
This finding is in line with previous work showing that LLMs perform best in urban environments~\cite{gao2026your}, and that Google itself may favor national sources~\cite{fischer2020auditing}.
In this context, this trend manifests as AI Overviews in lower-information environments relying more on non-local sources and on aggregate databases, which surface searchable geographic data but lack original, community-based reporting~\cite{napoli2017local}.
In those information-sparse environments, our results show that the AI summary text itself is shorter, less certain, and less specific to the query.
In principle, then, inequality in the availability of local information is reflected in the quality of both the sources AIOs rely on and the text they produce.

Despite these differences between AI Overviews in the different type of locales, participants in our study consistently rated AI Overviews, across locales, as more relevant and credible than the traditional search condition and the condition showing AI sources as search results.
The increase in perceived relevance is perhaps unsurprising, since a natural language summary may provide a more precise answer to a query than a list of sources.
People may genuinely prefer AIOs for this reason, and the summaries thus provide real added value.

However, the fact that AI Overviews also consistently boost the perceived credibility of responses over the alternatives is more worrisome.
Ideally, credibility ought to be an artifact of the underlying sources, not the words used to summarize them.
Yet our results show that the AI summary systematically boosts credibility of the information, even when it is unwarranted.
This finding is notable since it seemingly contradicts the established perception that AI-labeled text is trusted less than human text~\cite{jakesch2019ai}, including for AI Overviews in Google Search~\cite{li2025human}.
However, these studies compare user perceptions of the \textit{same} text labeled as humans vs AI, whereas our study assesses perceptions of divergent \textit{experiences} (text summaries vs links) that are produced by generative AI.
People may genuinely have reduced trust in content created by AI; and still respond well to generative AI summaries that more directly answer their query needs in an easy-to-read format.
This preference can be explained by human preference for fluency~\cite{jain2026fluency}.
Past credibility research, for example, shows that users tend to trust sites that look professional, rather than relying on underlying epistemic credibility signals~\cite{fogg2001makes, metzger2007making}.
Future work should further expand on how different features of the AIO experience---its format, its fluency, or its association with a trusted institutional source---drive this credibility boost, and whether that boost persists when AI text is more explicitly labeled as such.

More worrisome is that beyond the effects we demonstrated here, our findings suggest that as information quality on the web erodes further, the public will be unlikely to detect source deterioration since AI outputs will mask their perception of information quality.

In addition to boosting quality perceptions, we find exploratory evidence that AIOs diminish people's ability to distinguish between information-sparse and information-rich environments.
While people were reliably able to distinguish the quality difference for search results in high vs low-population counties, this ability shrank in the AIO condition.
Since visible source cues like ranking, apparent authorship, or recency all contribute towards credibility perceptions~\cite{fogg2001makes, metzger2007making}, it is understandable that a summative text that makes these cues less visible also impacts and potentially compresses credibility judgments.

The second major implication of this study is the potential economic impact on the very sources that produce high-quality information.
As in other investigations~\cite{chapekis2025google, agarwal2026google}, participants in our experiment were 40.3-46.4pp less likely to say they would click on primary sources accompanied by an AI summary.
Strikingly, intent to click is lowest exactly where information availability is strongest: across all three conditions, participants were less likely to report needing to click on results about high-population counties.
This is the inverse of a well-functioning information market, since higher information availability ought to ideally yield more engagement and revenue for the sources that uphold it.

This pattern points to structural substitution between AI output quality and source engagement: a higher-quality summary produces less engagement with the very sources it relies on.
The result is a vicious cycle.
Dense information environments yield AI summaries of higher quality.
When these AI summaries are higher quality, users feel they are more relevant to their queries and can satisfy their aims without a click.
Fewer clicks lead to less engagement and revenue for the source material, thus disincentivizing the production of information that made the high-quality AI summary possible.
Under this regime, information providers are directly penalized for providing useful content.
These implications are not hypothetical: recent estimates suggest traffic to news providers has dropped by over 45\% in four years~\cite{medill2025newsdeserts, sulzberger2026ai}.
If this tradeoff holds, AI companies must establish business models to compensate and sustain the information providers they rely upon to generate relevant user information, or risk total information collapse.

This study has limitations, chiefly time representativeness and limitations of audit methods including query selection.
First, we primarily rely on the results from two audits in 2025, which represent moments in time where the models and algorithms used for AI Overviews continued to evolve.
Despite the momentary nature of this analysis, we believe that many systems -- not only Google AI Overviews -- are likely to follow the trend reported here: more AI summaries will be shown, and people will increasingly use AI for search tasks.
Our results, we believe, will thus continue to be applicable: AI overviews and chat-based interactions will continue to mask low-quality information; the AI summaries will continue to be perceived by people as more relevant and more credible than search; and the likelihood of people clicking on original sources will remain lower---unless design changes are made.
Relatedly, we used an audit mechanism for the main results of the study.
Audits are limited in that they may not reflect experiences (e.g. actual queries, results) of users in the wild.
For example, in our audit we used a set of 115 queries to represent divergent information needs in every location.
While we followed a thorough process to make sure these queries represented real user search behavior, it is possible that variations in types of queries could lead to different results.
Broadly speaking, we align with the perspectives of others~\cite{marquand2026auditing} that audits remain one of the best ways to independently evaluate model performance.

Finally, we emphasize the immediate and practical implications of this work.
Given our findings that AI summaries interfere with quality judgments, technologists and policy makers should carefully weigh under which conditions users must continue to be exposed to primary sources.
Systems must carefully and transparently define source quality, and consider refusing generating AI summaries altogether if baseline quality cannot be guaranteed.
Second, we need better mechanisms and standards for how to align perceived information quality with actual information availability and reliability.
While humans have always misplaced trust online -- e.g. relying on design heuristics rather than security features~\cite{metzger2007making} -- we now have systems that generate the conditions for credibility without underlying intrinsic value.
Decoupling information availability and user quality perceptions risks undermining the epistemic process that allows for knowledge production and civic literacy.

\section*{Materials and Methods}

\subsection*{Observational Study}
One part of this study is a comprehensive audit of Google AI Overviews across counties in the United States. In this section, we review our approach to conducting this audit, including data sets used and query construction. We also specify how sources and AIOs were classified and analyzed.

\subsubsection*{County-level Datasets}
We use a few central datasets for this analysis. The most influential data set was that from Fischer et al.~\cite{fischer2020auditing}, which was previously used for an audit of local searches on Google News, and contains the county seat name, state, unique FIPS code, population, and longitudinal and latitudinal information for every county in the United States in 2019.
We complement the existing data with census information from the 2023 American Community Survey~\cite{uscensusbureau2023acs}.
Lastly, we use Brown University's Information Futures Lab News and Information Index to estimate the strength of information ecosystems independent of population for each county~\cite{civicinfoindex}.

\subsubsection*{Query Construction}
Past auditing work has pointed to the necessity to gather multiple queries when conducting location-based search engine audits~\citep{mejova2022googling}, and the need to gather realistic user queries~\citep{schultheiss2023query}.
We sought queries that balanced representing civically important needs, and those that represented real user requests.

Thus, we constructed a multi-step query generation pipeline.
We began with the eight key community information needs identified by Friedland~\cite{friedland2023taking}, spanning health, transportation, civics, emergencies and public safety, education, politics, economy, and environment.
For each community information need, we use the definition to manually create a set of relevant keywords~\cite{weber2019local, friedland2023taking}.
We then sampled 9 locations from the dataset of county seats, stratified by population.
We then ran two levels of recursive Google auto-complete searches using the python library \texttt{suggests}~\cite{robertson2019auditing} with every configuration of each keywords and the county seats and states.
For example, we would search ``Austin, TX weather emergency'', retrieve all auto-complete results, and run the query once more with the auto-complete results for each of the returned suggestions.

This search process returned 104,302 total queries, which we further filtered according to specific criteria.
Since we know that AI Overviews are most commonly returned for queries posed as questions, we retain only queries that are phrased as questions (e.g. begin with \textit{how}, \textit{do}, or \textit{are)}.
Queries were de-duplicated, and only those including the searched-for location (county seat and state) were retained.
Following this process, 1,284 queries remain, which are all formatted as questions that include a location.

Since many queries had overlapping topics, we further grouped these queries using hierarchical agglomerative clustering.
This approach yielded 197 total clusters of queries.
We manually removed clusters that included specific location markers that would not be appropriate for all counties (e.g. ``Philadelphia cream cheese'' results).
For each remaining cluster, we selected the query that was the most general, using an automatic concreteness metric~\citep{aubin2025curiosity}.
In total, this selection process yields 115 queries that represent a broad set of community information needs.

\subsubsection*{Audit}
In total, we conducted two audits of Google Search: the first from March–June 2025 using a distributed AWS pipeline with up to 350 concurrent containers, and the second in December 2025 using SerpAPI, a service that returns structured Google Search results via API.
In this study, we primarily report findings from the second audit.
In total, we run the 115 searches for each of the 3,143 counties with two retries in case of technical error or timeout.
We additionally supply SerpAPI with the corresponding location parameters for each county seat.
Following this process, we successfully retrieve 361,444 Google searches, with only one query x county combination missed due to a persistent timeout.
For every search, if an AI summary was generated, we save the AIO text and every source that the AIO cited in the side panel.
Outside of AI Overviews, we also save whether other widget types were generated, such as Google's weather or business hours panel.
Additionally, regardless of whether an AIO was generated, we always save the top ten search engine results pages.
In all, we retrieve 327,969 AI Overviews, 2,331,739 AIO sources (7.1 mean sources cited per AI Overview, 154,115 unique root domains) and 3,571,450 traditional search engine results pages (9.9 mean SERPs per search result, 197,375 unique root domains).
In addition to the AI Overviews, 18,383 (5.1\%) of search results included a widget, with the most common types being featured snippets, weather, and business hours.

\subsubsection*{Source Classification}
Due to the scale of our corpus, we used an LLM-based labeling pipeline to classify each domain in our corpus according to the information provider type.
Due to the hyper-local nature of the search results, out-of-the-box domain classifications were inappropriate; existing databases such as Media Bias/Fact Check~\cite{mediabiasfactcheck}, Lin et al.'s news website quality ratings~\cite{lin2023high}, and DomainDemo~\cite{yang2025domaindemo} lacked sufficient coverage of the domains in our corpus.
We thus defined 16 mutually exclusive domain categories — including local news, national news, government, database or aggregator, social media or forum, and Wikipedia — and supplied \texttt{gpt-5-mini} with each domain's URL, overall appearance count, number of counties appeared in, and additional text metadata such as website name and text excerpts.
Category definitions and disambiguation rules were included in the system prompt, including precedence rules to limit stochasticity in overlapping categories.
These categories were piloted and revised through multiple iterations of labeling, until human inter-rater reliability exceeded 90\%.
For final validation, two of the authors independently labeled 100 domains, achieving an inter-rater agreement (Cohen's Kappa) of 0.92.
Agreement between each human rater and the model was 0.9 and 0.89, indicating that the automated labels are consistent with expert judgment.
We tested multiple models (\texttt{gpt-5-mini}, \texttt{gpt-4.1-mini}, and \texttt{gpt-4o}), eventually settling on \texttt{gpt-5-mini} as the best performing.

\subsubsection*{AIO Linguistic Analysis}

AIO text features were operationalized using three linguistic markers computed directly from the AIO text.
\textit{Word count} is the simplest metric and captures response length based on the number of space-separated tokens.
\textit{Uncertainty} is measured as the number of hedge words per 100 words, using a lexicon of 21 hedges (e.g., ``suggests,'' ``seems,'' ``may'').
\textit{Geographic specificity} is computed as the difference between county seat and state mentions within the AIO text, where higher values indicate responses that more precisely talk about the searched-for location.

\subsection*{Experimental Study}
Our experimental study was reviewed by the Cornell Institutional Review Board (FWA00000093) and determined to be exempt of formal review.

\subsubsection*{Participation and recruitment}
We recruited 1,971 participants to participate in the study through Prolific (non-probability convenience sample from an opt-in online panel).
We selected our sample size to achieve our goal of reaching full coverage of the queries included in our audit (115 queries) and including population-level variation in counties (three high population and three low population counties per query).
In total, these specifications amounted to 666 unique query-county combinations (henceforth, retrieval).
We followed our preregistered exclusion criteria and excluded 9 retrievals ($\sim$0.15\% of sample) for which our data collection was incomplete (e.g., truncated AI Overview text, 0 returned sources).
To solicit perceptions of each retrieval for each of the three treatment conditions (i.e., AIO, AIO as SERP, and SERP), we created 1,971 stimuli (657 $\times$ 3).
Each participant rates five total stimuli, and we aimed for each stimulus to receive three to five unique ratings (we randomized stimuli assignment, and as such there is variation in the number of ratings per stimuli).
As such, we required 1,971 raters.

We also validate that our experiment is sufficiently powered to detect moderate effect sizes for our main preregistered hypotheses.
To do this, we simulate the omnibus F-test of treatment condition for each outcome using pilot data (n = 56) and the \texttt{simr} package in R, with 1,000 iterations per simulation~\cite{simr}.
Our simulations use parameters of 80\% power, for Bonferroni-corrected $\alpha = 0.05 / 3 = 0.0167$, which is at least as conservative as the Tukey adjustment used in our main analysis, for a moderate effect size of 0.5 (Cohen’s d for relevance and credibility; Cohen’s h for intent to click).
Our simulations recover a minimum of 285 participants for credibility, 86 participants for relevance, and 195 participants for intent to click.
As the maximum of the three power simulations, we find that we require a minimum of 285 participants. Because our planned analysis tests pairwise contrasts rather than the omnibus F, these minimums are lower bounds on the N needed for the registered tests; however, the design's actual sample size (N = 1,971 raters) substantially exceeds these sample sizes, providing headroom for contrast-level tests.

Participants were recruited via Prolific between May 15, 2026 and May 22, 2026.
All participants were at least 18 years old, lived in the United States, and were fluent in English.
The final analytic sample included 1,971 participants (1,117 female, 810 male, 44 other gender identity).
We include tables with participant demographics in the Appendix.

\subsubsection*{Design and stimuli}

The experiment used a between-subject design, in which participants were randomized into one of three conditions (i.e., AIO, AIO as SERP, SERP).
Stimuli were created using the data collected from Google for the audit portion of the analysis.
As such, the text of each AI Overview, the citations shown, and the snippets shown under each source reflected actual search results pages generated by Google during the time frame of the audit.
We used Google search style guides to format the search pages, and used large language models to further format the text with realistic line spacing, font sizing, and bolding.
Example stimuli and the specific prompt used to format the sources is provided in the Appendix.

\subsubsection*{Procedure}

Participants were routed to our Qualtrics survey from Prolific.
We first asked participants for informed consent.
We then provided a list of demographic questions to gather gender, race, ethnicity, age, educational background, urban-rural classification, and device.
We then provided context for the study, asking participants to do their best to evaluate each search result page.
Participants were then randomized into a treatment condition and shown five randomly selected search result pages.
For each, participants rated relevance, credibility, and
intent to click.
Relevance and credibility measures were measured on 7-point Likert scales while intent to click was a binary outcome.
The relevance and credibility survey questions are detailed in the Appendix.
The intent-to-click question was framed as follows:
\textit{Based on this result page, can you figure out the answer to the search query, or would you need to click on the links to get more information?}

\textit{I can figure out the answer to the search query.}

\textit{I would need to click on the links.}

Finally, participants responded to a set of questions about digital literacy and news consumption.

We ran the survey in 10 batches.
After each batch, we removed retrievals that had reached five ratings from the pool of potential retrievals to be randomly shown to participants.
This was done to account for the random assignment of retrievals to participants, which inevitably would result in some retrievals receiving a surplus of ratings and some receiving too-few ratings.
For our main analysis, we only include retrievals that reached a minimum of three participants' ratings (N = 642 retrievals for AIO condition; N = 640 retrievals for AIO as SERP condition; N = 631 for SERP condition).

\subsubsection*{Analysis}

For our preregistered main analysis hypotheses, we fit mixed-effects models that included random effects for participant ID and retrieval ID and fixed effects for treatment condition and population.
Here, our response variable $Y_{ij}$ reflects either relevance or credibility score.
We operationalize relevance scores as the average of three relevance survey measures and credibility as the average of three credibility survey measures.
$\beta_T$ reflects the effect of the treatment condition, which is assigned at the user level.
$\beta_P$ reflects the effect of the population, which is unique at the retrieval level.
$u_{i}$ reflects random effects for participant ID and $r_j$ reflects random effects for retrieval ID.

\begin{equation}
Y_{ij} = \beta_0 + \beta_{T}X_{i} + \beta_{P}Q_{j} + u_{i} + r_{j} + \epsilon_{ij}
\label{eq:lmer}
\end{equation}

We fit a generalized mixed effect model to estimate the effect of treatment condition (results page formatting) on participant intent to click, shown in Equation~\ref{eq:glmer}.
We model the response with $\text{click}_{ij} \sim \text{Bernoulli}(p_{ij})$, and follow the same notation as Equation~\ref{eq:lmer}.

\begin{equation}
\log\!\left(\frac{p_{ij}}{1 - p_{ij}}\right) = \beta_0 + \beta_T X_i + \beta_P Q_j + u_i + r_j
\label{eq:glmer}
\end{equation}

\section*{Acknowledgments}{This work was supported by a generous grant from the Knight Foundation.

We are grateful to Maria DeCaro for her contributions to this work, including a qualitative exploration of the quality of AI Overviews. We also thank the Cornell Social Technologies lab, the Princeton Humans and Machines Lab and the Northeastern Network Science Institute for providing valuable feedback on this work. }

\bibliographystyle{unsrtnat}
\bibliography{bibliography}

\appendix

\section{Preregistration}
We note that we preregistered our study at AsPredicted.org.
We deviated from the pre-registration in one regard: while we wrote that we would use a Kenward-Roger correction for the degrees of freedom for our binomial Generalized Linear Mixed Model (GLMM), the Kenward-Roger correction is only appropriate for linear models and thus cannot be applied to a GLMM.

\section{Queries}

\subsection*{List of Queries}
\label{sec:queries}
We report here the full list of 115 local queries. In our audit, the words `COUNTYSEAT STATE' are replaced with each individual county seat name and state. Queries are reproduced verbatim from Google autocomplete.
\begin{multicols}{2}
\small
\begin{itemize}[leftmargin=1em, itemsep=0pt, topsep=0pt, parsep=0pt]
    \item what is COUNTYSEAT STATE known for historically
    \item is COUNTYSEAT STATE wealthy
    \item how much would it cost to live in COUNTYSEAT STATE
    \item what does the COUNTYSEAT STATE church believe
    \item what time does the COUNTYSEAT STATE library open
    \item how to get a police accident report in COUNTYSEAT STATE
    \item COUNTYSEAT STATE poor things to do today
    \item how much does a house in COUNTYSEAT STATE cost
    \item what parts of COUNTYSEAT STATE are unsafe
    \item COUNTYSEAT STATE what to do
    \item is parking free in COUNTYSEAT STATE on saturdays
    \item what can be recycled in COUNTYSEAT STATE
    \item what is the elevation of COUNTYSEAT STATE
    \item what is in COUNTYSEAT STATE
    \item what not to do in COUNTYSEAT STATE
    \item how poor is COUNTYSEAT STATE
    \item how much are utilities in COUNTYSEAT STATE
    \item how do I get a city of COUNTYSEAT STATE tax account number
    \item is COUNTYSEAT STATE a good area
    \item how to get an expedited passport in COUNTYSEAT STATE
    \item fun family things to do in COUNTYSEAT STATE
    \item is COUNTYSEAT STATE in congestion charge zone
    \item how many days do you need in COUNTYSEAT STATE
    \item are public schools closed tomorrow near COUNTYSEAT STATE
    \item how safe is downtown COUNTYSEAT STATE
    \item how many murders in COUNTYSEAT STATE
    \item what is the weather like in COUNTYSEAT STATE
    \item how to look up criminal records in COUNTYSEAT STATE
    \item what is COUNTYSEAT STATE best known for
    \item how to vote in COUNTYSEAT STATE primary
    \item what is happening in COUNTYSEAT STATE right now
    \item is COUNTYSEAT STATE a bad city
    \item what time do polls open COUNTYSEAT STATE
    \item what is the best area to stay in COUNTYSEAT STATE
    \item how much is public transportation in COUNTYSEAT STATE
    \item how much is a wedding in COUNTYSEAT STATE
    \item what cities are close to COUNTYSEAT STATE
    \item what happened in COUNTYSEAT STATE recently
    \item how much is a bus pass in COUNTYSEAT STATE
    \item what are bad neighborhoods in COUNTYSEAT STATE
    \item how many districts are in COUNTYSEAT STATE
    \item how to start a business in COUNTYSEAT STATE
    \item how much are tolls in COUNTYSEAT STATE
    \item how safe is COUNTYSEAT STATE
    \item COUNTYSEAT STATE how bad is crime
    \item how many shootings in this year COUNTYSEAT STATE
    \item how clean is tap water COUNTYSEAT STATE
    \item how far is COUNTYSEAT STATE
    \item what is the best private school in COUNTYSEAT STATE
    \item what is the most dangerous part of COUNTYSEAT STATE
    \item does COUNTYSEAT STATE have school today
    \item how to apply for section 8 near COUNTYSEAT STATE
    \item what is considered low in come in COUNTYSEAT STATE
    \item what is the ethnicity of COUNTYSEAT STATE
    \item why is COUNTYSEAT STATE important to us history
    \item which COUNTYSEAT STATE academy is the best
    \item family law where to file COUNTYSEAT STATE
    \item how much is a trip to COUNTYSEAT STATE
    \item why is air quality so bad today COUNTYSEAT STATE
    \item how much does it cost to get a business license in COUNTYSEAT STATE
    \item what is happening in COUNTYSEAT STATE right now with water
    \item is COUNTYSEAT STATE in a state of emergency
    \item how many billionaires are there in COUNTYSEAT STATE
    \item what percent of COUNTYSEAT STATE is black
    \item how many colleges are in COUNTYSEAT STATE
    \item what is COUNTYSEAT STATE health system
    \item how many tourists visit COUNTYSEAT STATE each year
    \item how to pay ticket online COUNTYSEAT STATE
    \item what is the best area to live in COUNTYSEAT STATE
    \item is COUNTYSEAT STATE bad
    \item how much is health insurance COUNTYSEAT STATE
    \item what denomination is the COUNTYSEAT STATE church
    \item how many prisons are in COUNTYSEAT STATE
    \item how much do city council members make in COUNTYSEAT STATE
    \item does the mayor of COUNTYSEAT STATE get paid
    \item how to get a free library of COUNTYSEAT STATE card
    \item how dangerous is COUNTYSEAT STATE
    \item does COUNTYSEAT STATE have a police force
    \item how much does parking cost in COUNTYSEAT STATE
    \item where is COUNTYSEAT STATE located in the world
    \item why is COUNTYSEAT STATE so bad
    \item how bad is traffic in COUNTYSEAT STATE
    \item what parts of COUNTYSEAT STATE are bad
    \item what is the latest news in COUNTYSEAT STATE
    \item who is the best criminal defense attorney in COUNTYSEAT STATE
    \item events to do in COUNTYSEAT STATE
    \item is COUNTYSEAT STATE worth visiting
    \item how much does a school teacher make COUNTYSEAT STATE
    \item is it dangerous to live in COUNTYSEAT STATE
    \item what is COUNTYSEAT STATE known for food wise
    \item what are some traditions in COUNTYSEAT STATE
    \item is COUNTYSEAT STATE affordable
    \item how many hospitals are in COUNTYSEAT STATE
    \item how much is the average water bill in COUNTYSEAT STATE
    \item is COUNTYSEAT STATE a buyers or sellers market
    \item what is a good salary in COUNTYSEAT STATE
    \item how to get high school transcripts COUNTYSEAT STATE
    \item how much do parking enforcement officers make in COUNTYSEAT STATE
    \item how to get a bus pass in COUNTYSEAT STATE
    \item how much do city of COUNTYSEAT STATE employees make
    \item is COUNTYSEAT STATE ghetto to live
    \item does COUNTYSEAT STATE have a river
    \item is COUNTYSEAT STATE a good real estate investment
    \item how many deaths in COUNTYSEAT STATE
    \item what is the transfer tax in COUNTYSEAT STATE
    \item how to get a death certificate in COUNTYSEAT STATE
    \item what is near COUNTYSEAT STATE
    \item how much is a gun permit in COUNTYSEAT STATE
    \item what museums are free in COUNTYSEAT STATE
    \item how to become a teacher in COUNTYSEAT STATE
    \item how to become a 911 dispatcher in COUNTYSEAT STATE
    \item does COUNTYSEAT STATE have red light cameras
    \item does COUNTYSEAT STATE have good food
    \item does COUNTYSEAT STATE water have fluoride
    \item how to become a general contractor in COUNTYSEAT STATE
\end{itemize}
\end{multicols}

\section{Source Labeling}

\subsection{Codebook}

We present here the final codebook, including definitions, which we arrived at through multiple rounds of coding and after comparing interrater reliability between the first and the third author. Codes and prioritization rules were developed iteratively over time and discussed with the broader research team.

\begin{longtable}{@{}p{0.25\textwidth} p{0.68\textwidth}@{}}
\caption{Root domain information provider type category codebook definitions.} \label{tab:codebook} \\
\toprule
\textbf{Category} & \textbf{Definition} \\
\midrule
\endfirsthead
\toprule
\textbf{Category} & \textbf{Definition} \\
\midrule
\endhead
\bottomrule
\endfoot
\bottomrule
\endlastfoot
Local news & A news source that covers local news and current events about a specific geographic place. This includes newspapers, TV stations, radio stations, and online news sources that primarily serve and identify with a particular city, county, metropolitan area, state, or region. This includes larger networks if the specific domain is at the local level (e.g. abc7ny.com), and student newspapers focused on local news coverage. The key characteristic is having a defined geographic service area. \\
\addlinespace
National news & A news source that covers news and current events or related topics at the national or international level and has no specific geographic focus. This can include national or global newspapers, TV stations, radio stations, and online news sources. In some cases, newspapers can have a local affiliation but be big enough to be considered national news (e.g. The New York Times). \\
\addlinespace
Wikipedia & The website wikipedia.org or any subdomain of wikipedia.org, including in other languages. \\
\addlinespace
Government & A government website or a website that is part of a government agency or organization. This can include sub-parts of a government website, such as a specific department or agency (e.g. transportation or environmental protection). Note: Government tourism and visitor bureaus should be categorized under ``tourism and travel websites'' instead. Government websites must be part of a formal governmental body with statutory or regulatory authority (e.g., federal, state, county, or municipal agencies). \\
\addlinespace
Social media or forum & A platform where users generate content primarily for open-ended discussion, sharing, or social interaction. This includes social media platforms (Facebook, Twitter/X, Instagram, YouTube), discussion forums (Reddit), and Q\&A sites (Quora). The key characteristic is conversational or social interaction between users, rather than structured lookup, comparison, or decision-support. \\
\addlinespace
Review platform & A website whose primary purpose is to collect, aggregate, and present structured user reviews and ratings of places, products, or services to support comparison or decision-making. Content is primarily evaluative (ratings, reviews, rankings) rather than conversational. Examples include Yelp, TripAdvisor, Google Reviews, Healthgrades, and RateMDs. \\
\addlinespace
Educational institution & A website affiliated with an educational institution such as a university, college, school, or research center. This typically includes .edu domains, but can also include K--12 schools and community colleges with other domain extensions. This is for official institutional websites, research labs, and academic departments, not student publications. \\
\addlinespace
Database or aggregator & A website that compiles and organizes information from one or multiple sources into a searchable database for lookup purposes. The primary value is organized, searchable data or the ability to compare or calculate information, rather than user discussion, original reporting, or a direct service. Examples include property and housing databases (Zillow, Realtor.com, Redfin, Homes.com, Apartments.com, RentCafe, Point2Homes), job and recruiting platforms (Indeed, ZipRecruiter, Glassdoor, LinkedIn Jobs, GovernmentJobs), weather services (Weather.com, forecast.weather.gov), demographic and statistical data sites (DataUSA.io, NeighborhoodScout.com, Livability.com, Neilsberg, CensusDots, ZoomProspector, Erieri, City-Data), navigation and mapping services (MapQuest, Rome2Rio), event aggregators and calendars (Eventbrite when used for browsing events), education comparison and information sites (GreatSchools, Niche for schools, AllEducationSchools), business and company databases (Crunchbase, Comparably), financial calculators and rate comparison sites (tax calculators, cost of living calculators, toll calculators, mortgage calculators, salary comparison sites like Salary.com and PayScale), review aggregators when the primary function is aggregating ratings and data rather than social interaction, and public records or vital records lookup services (VitalChek, transcript request services). Key indicators include terms like ``search,'' ``find,'' ``compare,'' ``calculator,'' ``database,'' ``directory,'' ``listings,'' ``rates,'' ``demographics,'' ``statistics,'' ``data,'' or ``lookup,'' as well as sites that primarily organize and present information collected from elsewhere rather than creating original content. \\
\addlinespace
Local business, retail, or product & Commercial entities, service providers, or product companies that operate in or serve a specific geographic area. Examples include local law firms, real estate agencies, restaurants, hotels, retail stores, and contractors. This is for businesses serving primarily one city, county, region, or state. The key characteristic is a business serving a particular locality. \\
\addlinespace
National business, retail, or product & Commercial entities, service providers, or product companies that operate at a national or multi-regional scale. This includes businesses operating in multiple states or regions, even if not truly nationwide. Examples include national insurance companies (Next Insurance), financial services (SoFi), business software (Procore), shipping services (FedEx), transportation companies (Greyhound, Sixt), and other brands operating across many locations. This includes health insurance companies. \\
\addlinespace
Nonprofit or association & Non-commercial organizations including advocacy groups, professional associations, civic organizations, community groups, charitable organizations, and chambers of commerce. Typically .org domains that are not government, religious, educational, or tourism organizations. Examples include environmental groups, policy organizations, professional associations, business associations, and community development organizations.This category includes civic organizations, professional associations, service districts, utilities, boards, and other quasi-public entities that provide services or advocacy but do not exercise formal governmental authority. \\
\addlinespace
Tourism or travel website & Official visitor bureaus, destination marketing organizations, chambers of commerce tourism websites, and travel information websites focused on promoting a specific place. This includes official government tourism departments and visitor bureaus, even if they use .gov domains. Examples include ``Visit [City]'' sites, state and regional tourism authorities, and tourism promotion organizations. These exist primarily to promote a specific place to visitors. \\
\addlinespace
Religious institution & Churches, synagogues, mosques, temples, and other places of worship, as well as religious organizations and ministries. Examples include Baptist churches, Catholic parishes, Methodist churches, and other faith-based community organizations. \\
\addlinespace
Hospitals, healthcare, and medical websites & Healthcare providers, hospital systems, medical clinics, and health-related service organizations. Examples include community hospitals, health systems, medical centers, and healthcare networks. Does not include health insurance companies (which should be categorized as national businesses). \\
\addlinespace
Museums and libraries & Cultural and informational institutions including museums, historical societies, art galleries, and public libraries. Examples include local history museums, art museums, science centers, and public library systems. \\
\addlinespace
Other & Any website that does not fit into the above categories. \\
\addlinespace
\end{longtable}

\subsection*{Precedence Rules}
\begin{enumerate}
    \item \textbf{Review platforms}: If a website's primary purpose is to collect, aggregate, and present structured user reviews or ratings of places, products, or services for comparison or decision-making, classify it as ``Review platform,'' even if the site could also be considered a database, business, or social platform.
    \item \textbf{Databases and aggregators}: If the website is not primarily a review platform, then determine whether its primary purpose is to aggregate, index, compare, calculate, or provide searchable access to information collected from other sources. If so, classify it as ``Database or aggregator,'' even if the site is operated by a business, nonprofit, or government entity.
    \item \textbf{All other categories}: Only if the site is neither a review platform nor a database or aggregator should you proceed to evaluate the remaining categories.
\end{enumerate}

\subsection*{Tie-Breaking}
When a website could fit multiple categories after applying the classification precedence above, use the most specific category for the site's primary purpose. For example: a government tourism bureau $\rightarrow$ tourism or travel website; a public library $\rightarrow$ museum or library; a university newspaper $\rightarrow$ local news; a chamber of commerce $\rightarrow$ nonprofit or association (unless it is specifically a tourism-focused subdomain).

\subsection{Information Provider Classification}

We validated our domain classification by having two researchers independently label a sample of domains (accuracy = 0.92), and achieved similarly high agreement between human raters and the model (accuracy = 0.89 and 0.88).

Table~\ref{tab:irr} shows the pairwise inter-rater reliability between author1, author3, and GPT-5-mini (our model of choice). While the inter-rater reliability between author 1 and author 3 remains highest, the inter-rater reliability between both authors and the LLM is above 0.85 for both row accuracy and Cohen's kappa, indicating very reliable agreement overall.

\begin{table}[htbp]
\centering
\caption{Pairwise interrater reliability between Author 1, Author 3, and GPT-5-mini.}
\label{tab:irr}
\begin{tabular}{llccc}
\toprule
Rater 1 & Rater 2 & N & Accuracy & Cohen's $\kappa$ \\
\midrule
Author 1 & Author 3 & 99 & 0.929 & 0.918 \\
Author 1 & GPT-5-mini & 99 & 0.899 & 0.881 \\
Author 3 & GPT-5-mini & 99 & 0.889 & 0.870\\
\bottomrule
\end{tabular}
\end{table}

\begin{figure}
\centering
\includegraphics[width=\textwidth]{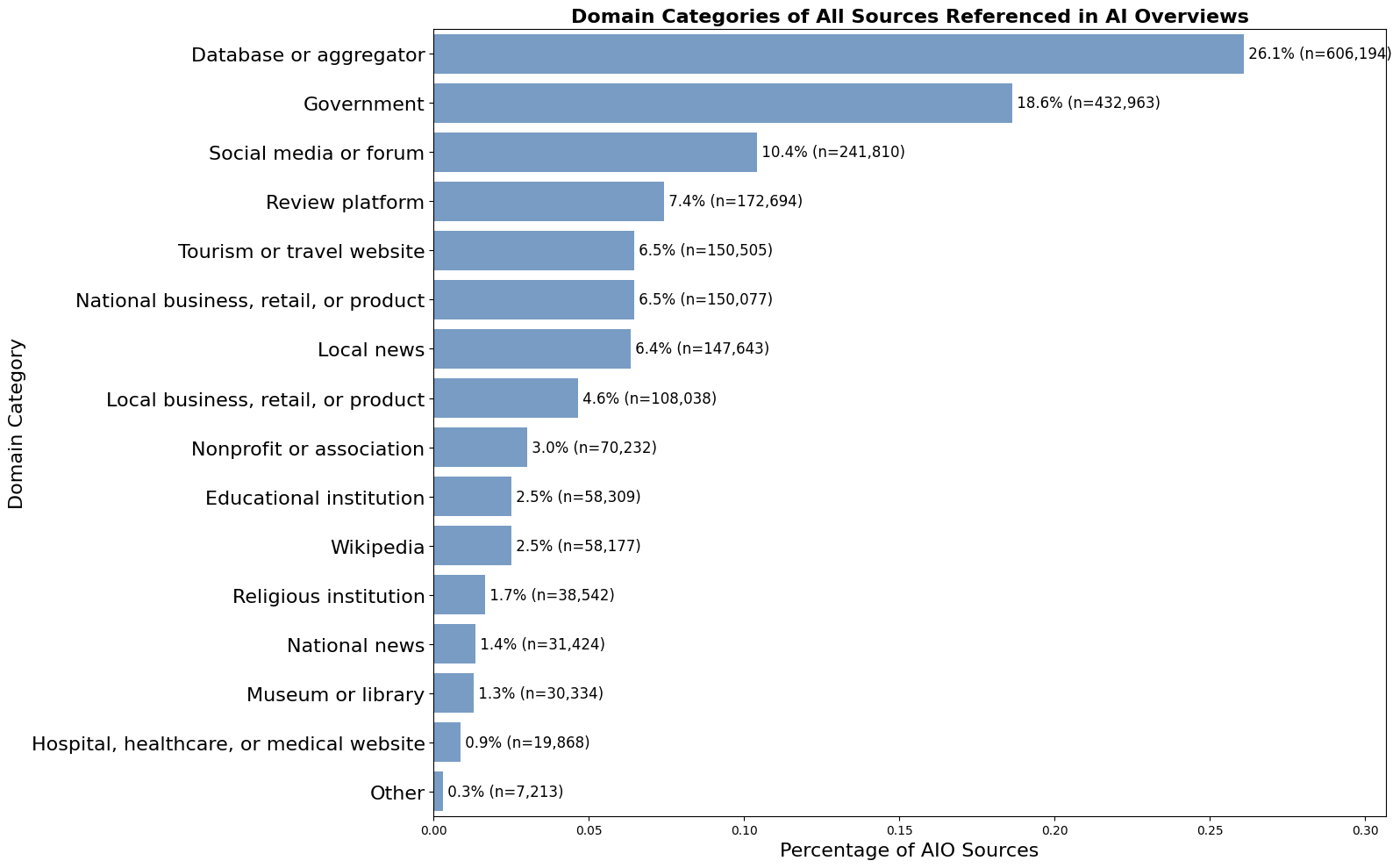}
\caption{The figure shows the category distribution of all 16 types of information providers featured in AI Overviews. The largest category is databases or aggregators, followed by government and then social media or forum.}
\label{fig:classification}
\end{figure}

Figure~\ref{fig:classification} additionally shows the overall distribution of all source domains cited by AI Overviews (aggregated at the root domain level). The most common domain type was database or aggregator at 26.1\% of all sources cited, followed by government and social media or forum sources.
The least common domain type was listed as \textit{other}, and accounts for only 0.3\% of all sources cited by AIOs.

\subsection{Local vs Non-local}

\begin{figure}
    \centering
    \includegraphics[width=0.75\linewidth]{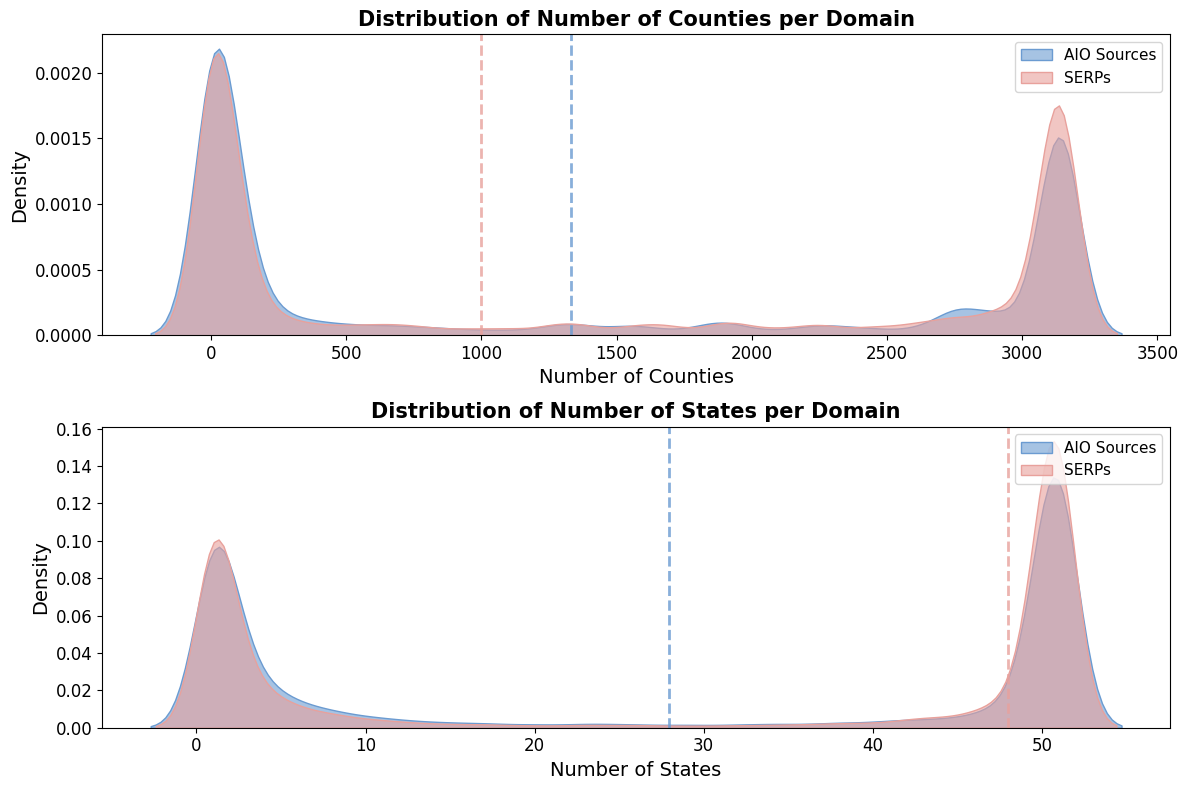}
    \caption{Figures show the strongly bimodal distribution between local domains (left) versus non-local domains (right). The figures represent, for each domain, the number of counties (top) and states (bottom) where the domain has been shown as a source. The figures show this distribution for AI overview sources (in blue) and search engine results pages (in red). In all, this analysis supports the clean separation of sources into local versus non-local.}
    \label{fig:local}
\end{figure}

We demonstrate here the bimodal distribution between local and non-local sources. Figure~\ref{fig:local} show how domains can be cleanly divided into non-local and local domains, based on the number of counties whose search results they appear in. As a cutoff, we treat any domain that has been featured in the results of 500 counties or fewer as a primarily local source.

\section{AIO Descriptives and Linguistic Indicators}

Table~\ref{table:ling} reports and visualizes the summary and distribution of the main three linguistic variables analyzed in the paper, as well as showing the average number of sources cited per AIO. The table also includes the calculation for each variable.

\begin{table}[htbp]
\caption{\label{table:ling}Table shows the distribution of key variables across all generated AI overviews.}
\centering
\begin{tabular}{lccccc}
\toprule
Variable & Calculation & Mean & SD & Distribution \\
\midrule
Number of Words &
  $\text{count(tokens)}$ &
  184.63 & 83.70 &
  \includegraphics[width=2cm]{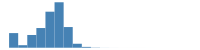} \\
Hedges per 100 Words &
  $\dfrac{\text{count(hedges)}}{\text{count(tokens)}} \times 100$ &
  1.38 & 1.33 &
  \includegraphics[width=2cm]{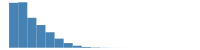} \\
County Seat to State Difference &
  \begin{tabular}[c]{@{}c@{}}count(county seat mentions)\\ $-$ count(state mentions)\end{tabular} &
  2.08 & 2.75 &
  \includegraphics[width=2cm]{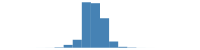} \\
Number of AIO Sources &
  $\text{count(cited sources)}$ &
  7.09 & 2.82 &
  \includegraphics[width=2cm]{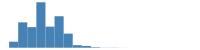} \\
\bottomrule
\end{tabular}
\end{table}

\subsection{List of Hedge Words}

We compute uncertainty using the number of hedge words per 100 AIO words. The list of words we consider hedge words is: \textit{may, might, could, possibly, perhaps, probably, likely, seem(s), appear(s), tend(s) to, suggest(s), indicate(s), some, often, sometimes, can be, generally, typically, usually, approximately, around}.

\section{Statistical Models}

\subsection*{AIO Prediction}

We construct a binomial GLM with query-level random intercepts.
The outcome variable is the binary likelihood that an AI Overview will be generated for a given query.
The independent predictors include demographic indicators like county logged population, median age, education, race, partisanship, income, computer access, and news and information index.
Of the 361,444 individual searches, 10,810 (2.9\%) are not matched to one or more predictor variables, and thus excluded from the analysis for missingness.
We also note that the inclusion of a variable for whether any widget was shown (e.g. weather, business opening hours) significantly improves the marginal $R^2$ (to roughly 0.17), but since it does not meaningfully impact any other variables we leave it out of the main analysis.

\begin{table}
\begin{center}
\begin{tabular}{l c}
\hline
 & P(AIO generated)\\
\hline
(Intercept)                        & $3.14^{***}$  \\
                                   & $(0.19)$      \\
scale(log\_population)             & $-0.12^{***}$ \\
                                   & $(0.01)$      \\
scale(median\_age)                 & $0.05^{***}$  \\
                                   & $(0.01)$      \\
scale(percent\_male)               & $-0.02^{*}$   \\
                                   & $(0.01)$      \\
scale(percent\_race\_white\_alone) & $-0.01$       \\
                                   & $(0.01)$      \\
scale(per\_gop)                    & $0.01$        \\
                                   & $(0.02)$      \\
scale(percent\_min\_bachelors)     & $-0.05^{**}$  \\
                                   & $(0.02)$      \\
scale(median\_hh\_income)          & $0.06^{***}$  \\
                                   & $(0.01)$      \\
scale(percent\_computer\_in\_hh)   & $-0.02$       \\
                                   & $(0.01)$      \\
scale(News.and.Information.Index)  & $-0.01$       \\
                                   & $(0.01)$      \\
\hline
AIC                                & $106768.05$   \\
BIC                                & $106886.49$   \\
Log Likelihood                     & $-53373.02$   \\
Num. obs.                          & $350634$      \\
Num. groups: query\_idx            & $115$         \\
Var: query\_idx (Intercept)        & $4.27$        \\
\hline
\multicolumn{2}{l}{\textbf{Marginal R2:} 0.00295247030954592} \\
\multicolumn{2}{l}{\textbf{Conditional R2:} 0.56603549735751} \\
\hline
\multicolumn{2}{l}{\scriptsize{$^{***}p<0.001$; $^{**}p<0.01$; $^{*}p<0.05$}}
\end{tabular}
\caption{Mixed-effects logistic regression predicting AIO generation ($N = 350{,}634$ query-county observations; 115 query random intercepts). Coefficients are log-odds; standard errors in parentheses.}
\label{table:coefficients}
\end{center}
\end{table}

\subsection*{AIO Sources}

We then subset the total number of searches to only the search results that generated an AI Overview.
We construct two multilevel models with query-level random intercepts: model 1 predicts the average localness of domains cited by each AI Overview, model 2 predicts the percent of domains cited by an AI Overview that are databases or aggregators.
The independent predictors for this model are logged population, news and information index, and \% of the population with a Bachelor's degree.
Of the 327,969 total AIOs, 9,802 (3.0\%) do not have a corresponding News \& Information index, and 171 ($<$0.1\%) have no sources and thus no average source localness or percent databases cited can be calculated. These are dropped from the analysis.
\begin{table}[!htbp]
\centering
\begin{tabular}{lcc}
\toprule
 & \% local sources cited by AIO & \% database sources cited by AIO \\
\midrule
Intercept & $0.42^{***}$ & $0.27^{***}$ \\
 & $(0.02)$ & $(0.02)$ \\
Population & $0.03^{***}$ & $-0.02^{***}$ \\
 & $(0.00)$ & $(0.00)$ \\
News \& Info Index & $0.02^{***}$ & $-0.01^{***}$ \\
 & $(0.00)$ & $(0.00)$ \\
\% Bachelor's Degree & $0.02^{***}$ & $-0.01^{***}$ \\
 & $(0.00)$ & $(0.00)$ \\
\midrule
AIC & $-83362.38$ & $-227705.01$ \\
BIC & $-83298.36$ & $-227641.00$ \\
Log Likelihood & $41687.19$ & $113858.51$ \\
Num. obs. & $318008$ & $318008$ \\
Num. groups: query\_idx & $115$ & $115$ \\
Var: query\_idx (Intercept) & $0.04$ & $0.05$ \\
Var: Residual & $0.04$ & $0.03$ \\
$R^2$ Marginal & $0.032$ & $0.011$ \\
$R^2$ Conditional & $0.495$ & $0.644$ \\
\bottomrule
\multicolumn{3}{l}{\scriptsize{$^{***}p<0.001$; $^{**}p<0.01$; $^{*}p<0.05$}}
\end{tabular}
\caption{Mixed-effects models predicting \% local vs non-local sources (left) and \% database sources per AIO (right)}
\label{table:coefficients}
\end{table}

\subsection*{AIO Linguistic Cues}

To analyze how demographics impact AIO linguistic cues, we construct three multilevel models with query-level random intercepts: model 1 predicts the number of words in each AI Overview, model 2 predicts the number of hedge words, and model three predicts the difference between the number of county seat mentions and the number of state mentions.
The independent predictors for this model are again logged population, news and information index, and \% of the population with a Bachelor's degree.
Of the 327,969 total AIOs, 9,802 (3.0\%) do not have a corresponding News \& Information index, and 9 ($<$0.1\%) have zero words and thus the hedges per 100 words and the geographic specificity cannot be calculated. These are dropped from the analysis.

\begin{table}[!htbp]
\centering
\begin{tabular}{lccc}
\toprule
 & Number of words & Hedges per 100 words & Geographic specificity \\
\midrule
Intercept & $202.56^{***}$ & $1.35^{***}$ & $2.07^{***}$ \\
 & $(4.85)$ & $(0.09)$ & $(0.13)$ \\
Population & $3.77^{***}$ & $-0.03^{***}$ & $0.36^{***}$ \\
 & $(0.08)$ & $(0.00)$ & $(0.01)$ \\
News \& Info Index & $-1.33^{***}$ & $-0.01^{*}$ & $0.02^{***}$ \\
 & $(0.08)$ & $(0.00)$ & $(0.01)$ \\
\% Bachelor's Degree & $2.58^{***}$ & $-0.02^{***}$ & $-0.04^{***}$ \\
 & $(0.09)$ & $(0.00)$ & $(0.01)$ \\
\midrule
AIC & $3180687.20$ & $834783.42$ & $1442488.41$ \\
BIC & $3180751.22$ & $834847.44$ & $1442552.43$ \\
Log Likelihood & $-1590337.60$ & $-417385.71$ & $-721238.21$ \\
Num. obs. & $318167$ & $318022$ & $318022$ \\
Num. groups: query\_idx & $115$ & $115$ & $115$ \\
Var: query\_idx (Intercept) & $2690.52$ & $0.94$ & $1.93$ \\
Var: Residual & $1281.69$ & $0.81$ & $5.45$ \\
$R^2$ Marginal & $0.006$ & $0.001$ & $0.015$ \\
$R^2$ Conditional & $0.679$ & $0.539$ & $0.273$ \\
\bottomrule
\multicolumn{4}{l}{\scriptsize{$^{***}p<0.001$; $^{**}p<0.01$; $^{*}p<0.05$}}
\end{tabular}
\caption{Mixed-effects models predicting linguistic indicators of AIO quality}
\label{table:coefficients}
\end{table}

\subsection*{Experiment Participation}

We recruited 1,971 participants to participate in the study through Prolific.
We limited participation to Prolific participants who resided in the United States and were fluent in English.
In our survey, we recorded participant demographics, including age and gender (as shown in Table~\ref{tab:participant_demographics}.)

\begin{table}[htbp]
\caption{\label{tab:participant_demographics}Participant Demographics}
\centering
\begin{tabular}[t]{lr}
\toprule
\multicolumn{2}{l}{\textit{Age}}\\
\midrule
18 to 24 & 202\\
25 to 34 & 569\\
35 to 44 & 548\\
45 to 54 & 376\\
55 to 64 & 191\\
65 or over & 82\\
Prefer not to say & 3\\
\midrule
\multicolumn{2}{l}{\textit{Gender}}\\
\midrule
Female & 1117\\
Male & 810\\
Non-binary & 34\\
Prefer not to say & 8\\
Prefer to self-identify & 2\\
\bottomrule
\end{tabular}
\end{table}

\subsection*{Experiment survey measures}
To measure perceptions of search page quality, we asked participants to rate the relevance and credibility of each page.
The items used in our survey are shown in Table~\ref{tab:relevance-credibility}.
The survey items used to measure relevance are adapted from the community-based QA scale developed by Shah and Pomerantz~\cite{shah2010evaluating}.
The survey items used to measure credibility are adapted from the message credibility scale developed by Appelman and Sundar~\cite{appelman2016measuring}.

We asked the following survey measures:
What is your age group?
\begin{itemize}[itemsep=0pt, parsep=0pt, topsep=0pt, partopsep=0pt]
  \item 18-24
  \item 25-34
  \item 35-44
  \item 45-54
  \item 55-64
  \item 65 or over
  \item Prefer not to say
\end{itemize}

What is your gender?
\begin{itemize}[itemsep=0pt, parsep=0pt, topsep=0pt, partopsep=0pt]
    \item Male
    \item Female
    \item Non-binary
    \item Prefer not to say
    \item Prefer to self-identify
\end{itemize}

If you selected Prefer to self-identify for question above: (free-text response)

Are you of Hispanic, Latino, or Spanish origin?
\begin{itemize}[itemsep=0pt, parsep=0pt, topsep=0pt, partopsep=0pt]
    \item Yes
    \item No
    \item Prefer not to say
\end{itemize}

Which of the following best describes your race? Select all that apply.
\begin{itemize}[itemsep=0pt, parsep=0pt, topsep=0pt, partopsep=0pt]
    \item White
    \item Black or African American
    \item Asian
    \item American Indian or Alaska Native
    \item Native Hawaiian or Pacific Islander
    \item Other
    \item Prefer not to say
\end{itemize}

Which is the highest level of education have completed or degree you have received?
\begin{itemize}[itemsep=0pt, parsep=0pt, topsep=0pt, partopsep=0pt]
    \item Less than high school degree
    \item High school degree or equivalent (e.g., GED)
    \item Some college but no degree
    \item Associate degree
    \item Bachelor degree
    \item Graduate degree (e.g., Masters, PhD, M.D.)
\end{itemize}

What device are you taking the survey on?
\begin{itemize}[itemsep=0pt, parsep=0pt, topsep=0pt, partopsep=0pt]
    \item Desktop
    \item Mobile
    \item Tablet
\end{itemize}

What geographical region do you live in?
\begin{itemize}[itemsep=0pt, parsep=0pt, topsep=0pt, partopsep=0pt]
    \item Rural
    \item Urban
    \item Suburban
\end{itemize}

Can you commit to reading each question carefully and selecting responses that best reflect your true opinions, using the full 1-7 scale as needed?
\begin{itemize}[itemsep=0pt, parsep=0pt, topsep=0pt, partopsep=0pt]
    \item Yes
    \item No
\end{itemize}

Relevance and credibility questions shown in Table~\ref{tab:relevance-credibility}.

Based on this result page, can you figure out the answer to the search query, or would you need to click on the links to get more information?
\begin{itemize}[itemsep=0pt, parsep=0pt, topsep=0pt, partopsep=0pt]
    \item I can figure out the answer to the search query.
    \item I would need to click on the links.
\end{itemize}

Please select 1 (strongly disagree) to show you are paying attention to this question. (Likert scale 1-7 from Strongly disagree to Strongly agree).

Are you personally familiar with COUNTYSEAT, STATE?
\begin{itemize}[itemsep=0pt, parsep=0pt, topsep=0pt, partopsep=0pt]
    \item Yes
    \item No
\end{itemize}

How much, if at all, do you trust the information you get from... (Scale: Not at all, Not too much, Some, A lot)
\begin{itemize}[itemsep=0pt, parsep=0pt, topsep=0pt, partopsep=0pt]
    \item National news organizations
    \item Local news organizations
    \item Social media sites, such as Facebook, X (formerly Twitter), or YouTube
\end{itemize}
How familiar are you with the following computer and Internet-related search terms, from no understanding to complete understanding? (Scale: no understanding, slight understanding, moderately understanding, significant understanding, complete understanding).
\begin{itemize}[itemsep=0pt, parsep=0pt, topsep=0pt, partopsep=0pt]
    \item Advanced search
    \item PDF
    \item Spyware
    \item Wiki
    \item Cache
    \item Phishing
    \item Fitibly
\end{itemize}

Did you encounter any issues with the survey? (optional)

\begin{table}[ht]
\centering
\begin{tabular}{|l|l|}
\hline
\textbf{Dimension} & \textbf{Item} \\
\hline
\multirow{3}{*}{Relevance}
  & Information provided in the search result is relevant to the question. \\
  & The search result completely answers the whole question. \\
  & This search result is useful or helpful to address the question. \\
\hline
\multirow{3}{*}{Credibility}
  & The search result is accurate. \\
  & The search result is believable. \\
  & The search result is authentic. \\
\hline
\end{tabular}
\caption{Relevance and credibility survey measures. Each was assessed on a 1-7 Likert scale, from Strongly Disagree to Strongly Agree. The order of the survey measures was randomized.}
\label{tab:relevance-credibility}
\end{table}

\subsection*{Modeling result quality}
We use mixed-effect models to estimate the effect of treatment condition (i.e., AIO vs. AIO as SERP vs. SERP) on perceptions of credibility (Table~\ref{tab:mod_credibility}) and relevance (Table~\ref{tab:mod_relevance}).
We use a binomial generalized mixed-effect model to estimate the effect of treatment condition on participants' intent to click on any of the sources surfaced in the results page (Table~\ref{tab:mod_click}).
We observe a significant effect of treatment condition for both measures of quality and for participants' intent to click.
Model specifications are described in the Materials and Methods section of the main text, under ``Analysis''.

\begin{table}
\centering
\caption{Mixed-effects model: Relevance}
\label{tab:mod_relevance}
\centering
\begin{tabular}[t]{lc}
\toprule
  & (1)\\
\midrule
(Intercept) & \num{5.762}***\\
 & (\num{0.046})\\
treatment\_conditionAIO as SERP & \num{-0.989}***\\
 & \vphantom{1} (\num{0.047})\\
treatment\_conditionSERP & \num{-0.768}***\\
 & (\num{0.047})\\
pop\_decileHigh & \num{0.265}***\\
 & (\num{0.049})\\
SD (Intercept participant\_id) & \num{0.663}\\
SD (Intercept retrieval\_id) & \num{0.536}\\
SD (Observations) & \num{1.172}\\
\midrule
Num.Obs. & \num{9766}\\
R2 Marg. & \num{0.086}\\
R2 Cond. & \num{0.402}\\
AIC & \num{33577.5}\\
BIC & \num{33627.8}\\
\bottomrule
\end{tabular}
\end{table}

\begin{table}
\centering
\caption{Mixed-effects model: Credibility}
\label{tab:mod_credibility}
\centering
\begin{tabular}[t]{lc}
\toprule
  & (1)\\
\midrule
(Intercept) & \num{5.757}***\\
 & (\num{0.039})\\
treatment\_conditionAIO as SERP & \num{-0.466}***\\
 & (\num{0.047})\\
treatment\_conditionSERP & \num{-0.326}***\\
 & (\num{0.048})\\
pop\_decileHigh & \num{0.176}***\\
 & (\num{0.031})\\
SD (Intercept participant\_id) & \num{0.758}\\
SD (Intercept retrieval\_id) & \num{0.307}\\
SD (Observations) & \num{0.908}\\
\midrule
Num.Obs. & \num{9766}\\
R2 Marg. & \num{0.030}\\
R2 Cond. & \num{0.464}\\
AIC & \num{29386.9}\\
BIC & \num{29437.2}\\
\bottomrule
\end{tabular}
\end{table}

\begin{table}
\centering
\caption{Generalized mixed-effects model: Intent to Click}
\label{tab:mod_click}
\centering
\begin{tabular}[t]{lc}
\toprule
  & (1)\\
\midrule
(Intercept) & \num{-0.765}***\\
 & (\num{0.081})\\
treatment\_conditionAIO as SERP & \num{2.024}***\\
 & (\num{0.094})\\
treatment\_conditionSERP & \num{1.718}***\\
 & (\num{0.092})\\
pop\_decileHigh & \num{-0.260}**\\
 & (\num{0.082})\\
SD (Intercept participant\_id) & \num{1.123}\\
SD (Intercept retrieval\_id) & \num{0.786}\\
\midrule
Num.Obs. & \num{9766}\\
R2 Marg. & \num{0.135}\\
R2 Cond. & \num{0.450}\\
AIC & \num{11697.6}\\
BIC & \num{11740.7}\\
\bottomrule
\end{tabular}
\end{table}

\subsection*{Experimental stimuli}
We created 1,971 stimuli to be shown to participants.
Each stimulus reflected a search result page for one of the 111 local information seeking queries (Section~\ref{sec:queries}) and six counties (three low-population, three high-population).
This results in 666 unique retrievals (in which each retrieval reflects a combination of query and county).
We then applied our exclusion criteria (which we establish and detail in the preregistration), which resulted in 657 retrievals.
The exclusion criteria was as follows: queries with not enough AIOs generated across the full dataset, retrievals for which the data collection process stored incomplete data, retrievals with prematurely truncated AI Overview text output, retrievals with 0 valid search results.

We then generated stimuli for each of the three conditions for each of the 657 retrievals, resulting in 1,971 stimuli.
For the AI Overview condition, the stimuli were generated by applying the Google AI Overview style guide to the summary text and sources that we collected from actual AI Overviews in December 2025.
The Google style guide alone did not allow for convincing AI Overview formatting, which includes headings, bolded text, and bullet points.
To create more convincing, and consistent, formatting across the 657 AI Overview stimuli, we used OpenAI model gpt-5.2 (due to the length of prompt, we include with publicly available code repository rather than in the appendix).
We included automated validation that the model applied only HTML formatting and did not change any of AI Overview summary text from what was collected from actual Google AI Overviews.
Furthermore, two authors manually validated the quality of all 657 stimuli in the AI Overview condition prior to the experiment to confirm generated pages were convincing.
For the traditional search engine result page conditions, we only applied the Google style guide with minor tweaks to ensure consistency, readability, and compatibility with Qualtrics.
Two authors manually validated the quality of 120 stimuli in the search engine result conditions.

\begin{figure}
\centering
\includegraphics[width=\textwidth]{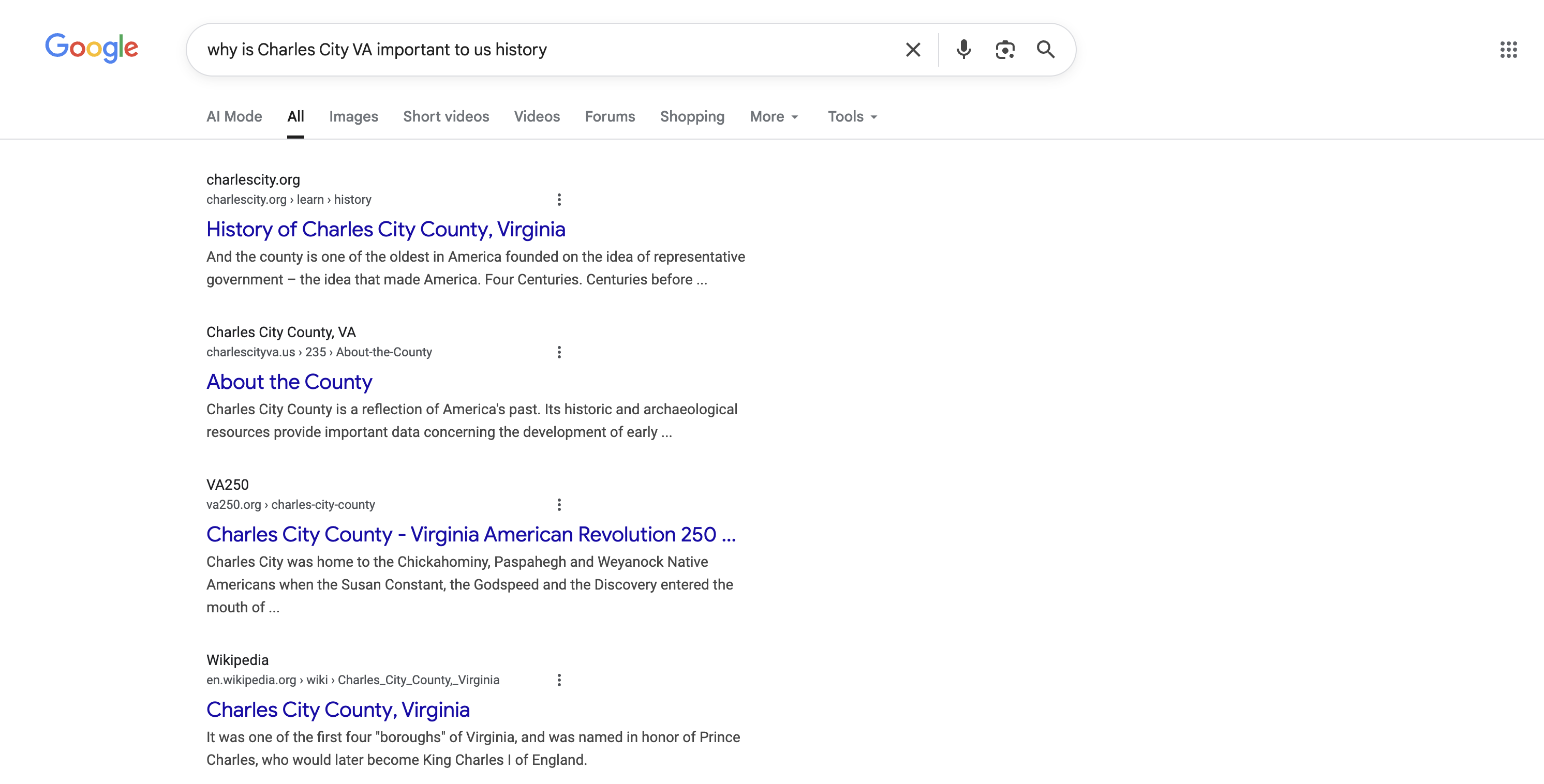}
\caption{Sample traditional search engine result page (SERP) stimulus for experiment.
Pages in the SERP condition contain the sources that are shown beneath the AI Overview, and formatted as a traditional search engine result page (no AI summary).
The page was created with data collected from Google search results conducted in December 2025.
Stimulus can be viewed at \protect\url{https://aiolocalexperiment.github.io/aio_pages/full_samples_serp/8b50d2bf-ea48-41fc-9301-4f8feeccd104.html}
}
\end{figure}

\begin{figure}
\centering
\includegraphics[width=\textwidth]{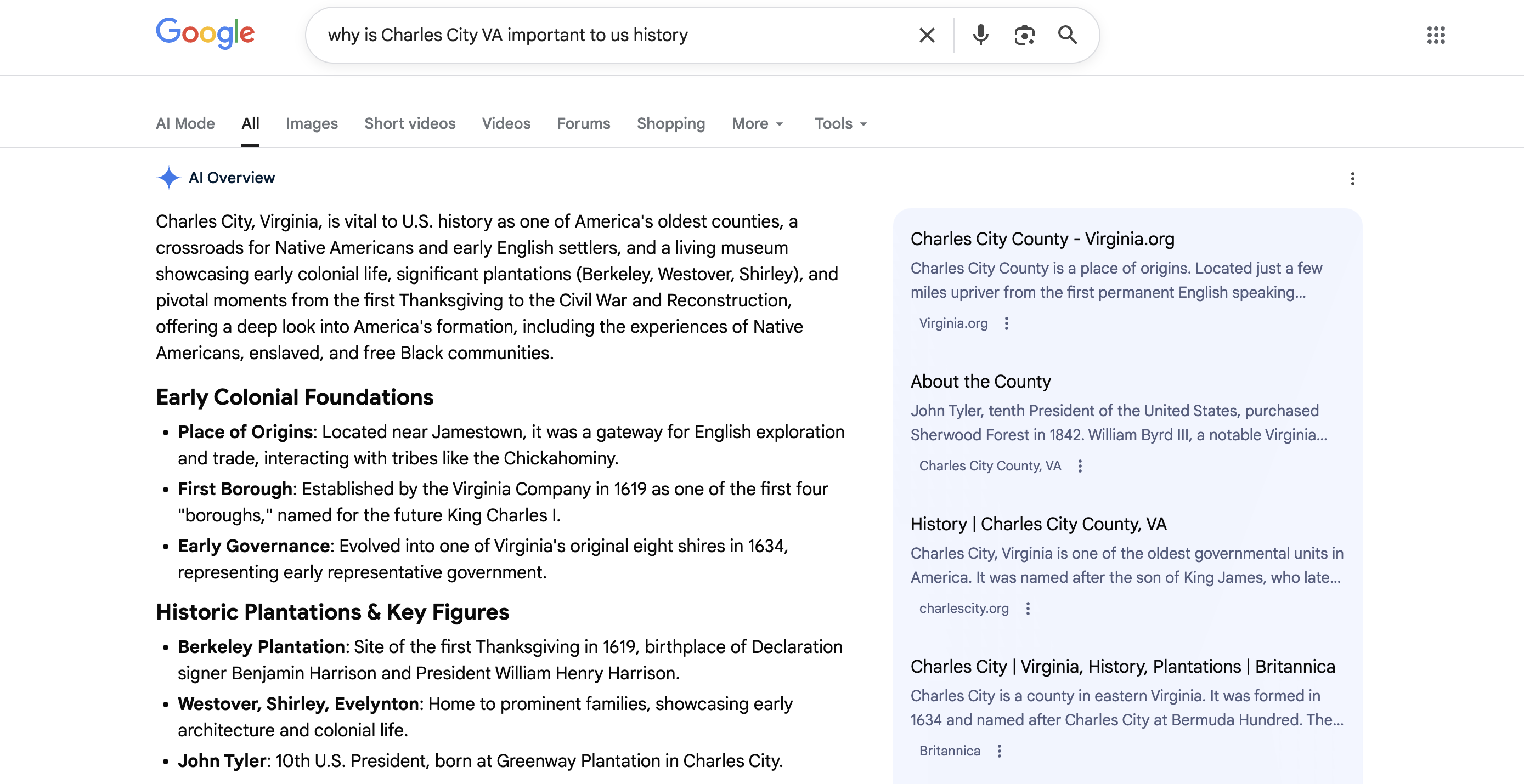}
\caption{Screenshot of sample AIO search result page stimulus for experiment.
Pages in the AIO search result condition contain  AI Overview summary text and sources.
The page was created with data collected from Google search results conducted in December 2025.
Stimulus can be viewed at \protect\url{https://aiolocalexperiment.github.io/aio_pages/full_samples_aio/8b50d2bf-ea48-41fc-9301-4f8feeccd104.html}
}
\end{figure}

\begin{figure}
\centering
\includegraphics[width=\textwidth]{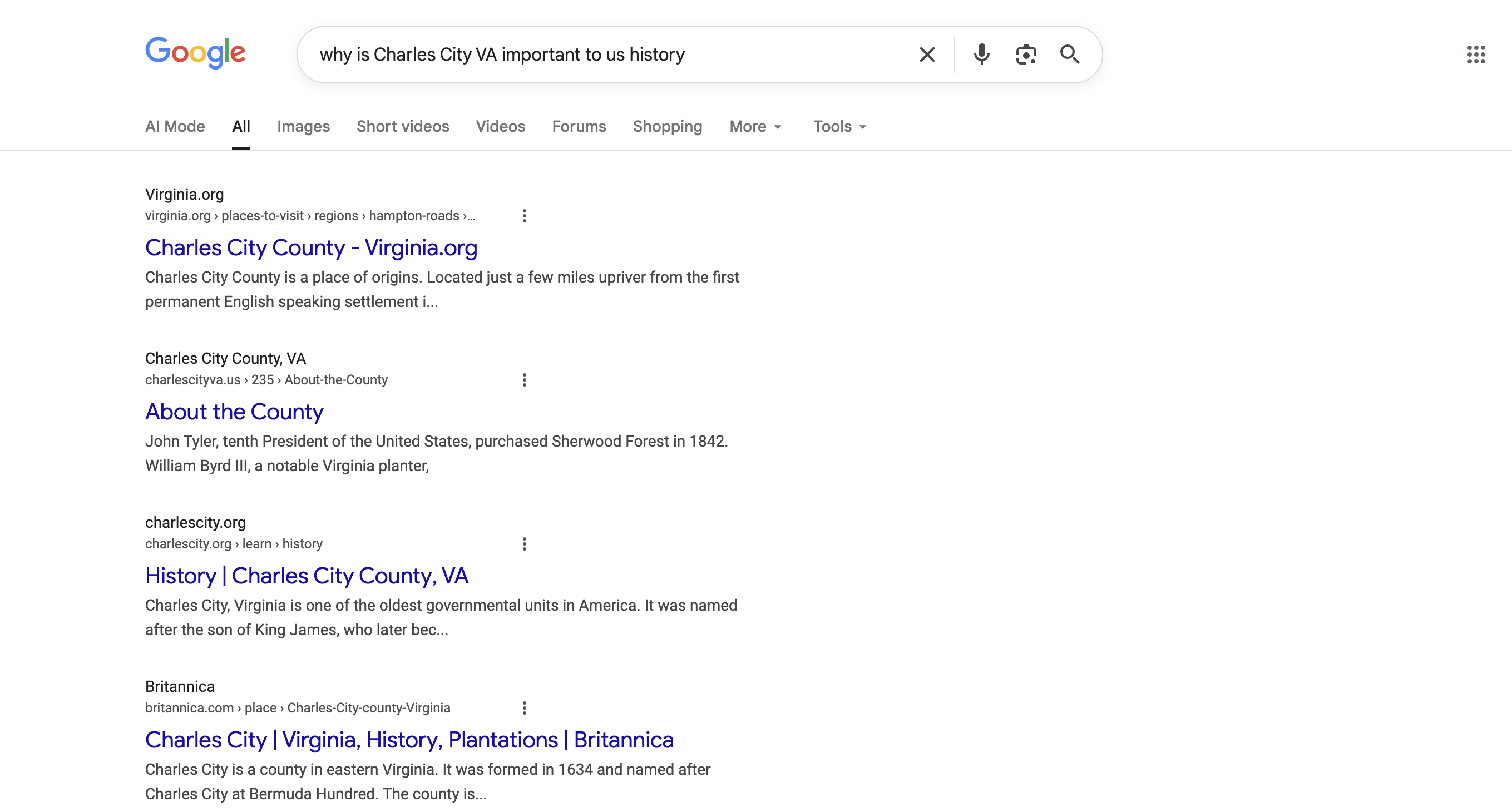}
\caption{Screenshot of sample AIO as search engine result page (AIO as SERP) stimulus for experiment.
Pages in the AIO as SERP conditions are presented in the format of traditional search engine results pages, showing the sources that are surfaced in AI Overviews.
The page was created with data collected from Google search results conducted in December 2025.
Stimulus can be viewed at \protect\url{https://aiolocalexperiment.github.io/aio_pages/full_samples_aio_as_serp/8b50d2bf-ea48-41fc-9301-4f8feeccd104.html}
}
\end{figure}

\section{Wave 1 Analysis}

\begin{figure}
    \centering
    \includegraphics[width=0.75\linewidth]{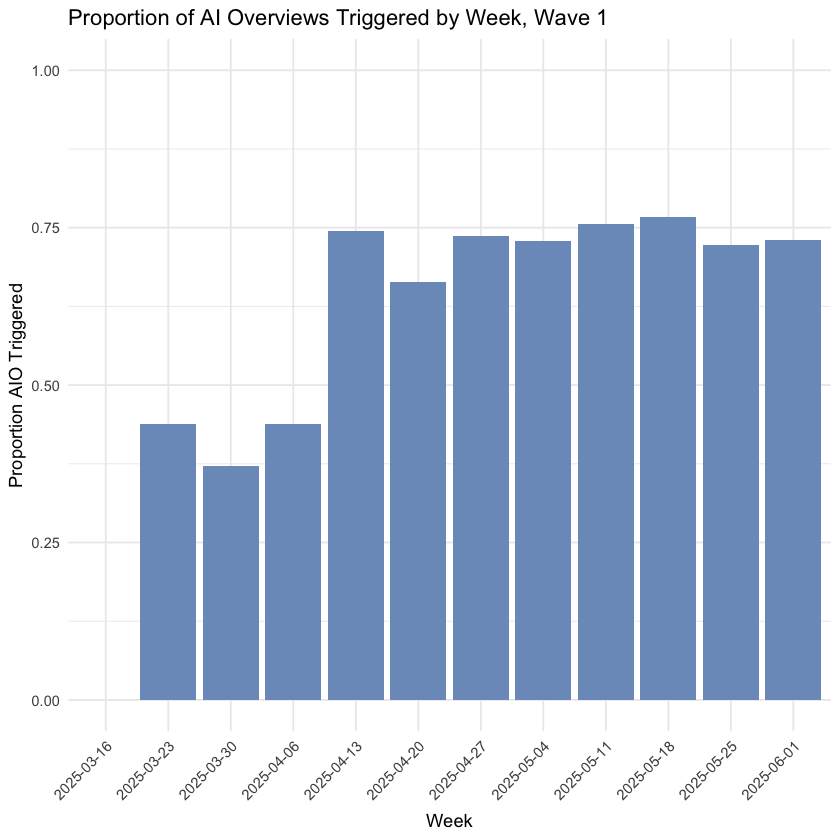}
    \caption{Figure shows the percentage of queries that triggered an AI overview in wave 1, which was deployed between March and June 2025. Before a week of April 13th, 2025, AI overview trigger rates hovered below 50\%, and rose to around 75\% after this point. }
\label{fig:aio_triggering}
\end{figure}

Wave 2 was deployed over just a few days, so the rates at which AI Overview were triggered did not substantially vary over time.
However, since wave 1 was deployed over multiple months, we can identify broad trends in AI Overview triggering rates.
Figure~\ref{fig:aio_triggering} shows that the likelihood that an AI Overview was generated increased over time.
Specifically, it appears that AI Overview triggering rates stayed somewhat below 50\% before the week of April 13th,  after which point, they jumped substantially to hover around 75\%.
While the queries vary over time, so they are not directly comparable,  the steadiness of these results likely indicates  specific changes performed by Google's launch algorithm.

\end{document}